\documentclass[prl,a4paper,twocolumn,superscriptaddress,longbibliography]{revtex4-2}

\usepackage{amssymb}
\usepackage{amsmath}
\usepackage{amsfonts}
\usepackage{graphicx}
\usepackage{bm}
\usepackage[usenames,dvipsnames]{xcolor}
\usepackage{multirow}
\usepackage{comment}
\usepackage{pgfplots}
\usepackage{tikz}

\usepackage[colorlinks,citecolor=blue,linkcolor=red,urlcolor=blue]
{hyperref}

\makeatletter
\newcommand\footnoteref[1]{\protected@xdef\@thefnmark{\ref{#1}}\@footnotemark}
\makeatother

\usepackage{amssymb}
\usepackage{amsmath}
\usepackage{amsfonts}
\usepackage{braket}
\usepackage{graphicx}
\usepackage{bm}
\usepackage{color}
\usepackage{multirow}
\usepackage{natbib}
\usepackage{hyperref}
\usepackage[normalem]{ulem}
\usepackage{verbatim}
\usepackage{dcolumn}
\usepackage{ulem}
\usepackage{float}

\usepackage[dvipsnames]{xcolor}

\def \be {\begin{equation}}
\def \ee {\end{equation}}
\def \bea {\begin{align}}
\def \eea {\end{align}}

\def \BEA {\begin{eqnarray}}
\def \EEA {\end{eqnarray}}

\def \BC {\begin{cases}}
\def \EC {\end{cases}}

\newcommand{\aleq}[1]{
\begin{equation}
    \begin{aligned}
    #1
    \end{aligned}
\end{equation}
}

\usepackage{xcolor} 
\usepackage{graphicx}
\usepackage{dcolumn}
\usepackage{bm}

\def \be {\begin{equation}}
\def \ee {\end{equation}}

\begin{document}

\title{Interplay of buckling and spin-reorientation transitions in two dimensional flexible  materials}

\author{K. A. Maslov}
\affiliation{A. F.~Ioffe Physico-Technical Institute, 194021 St.~Petersburg, Russia} 
\affiliation{St. Petersburg State University, 198504 St. Petersburg, Russia}

\author{V. Yu. Kachorovskii}

\affiliation{A. F.~Ioffe Physico-Technical Institute, 194021 St.~Petersburg, Russia}

\author{I. S. Burmistrov}

\affiliation{\mbox{L. D. Landau Institute for Theoretical Physics, Semenova 1-a, 142432, Chernogolovka, Russia}}

\affiliation{Laboratory for Condensed Matter Physics, HSE University, 101000 Moscow, Russia}

\begin{abstract}
  We study response  of an elastic  magnetic system---such as nanotube, nanoribbon, or two-dimensional flexible material---to  external magnetic   and elastic fields. We demonstrate  that the strong coupling between elastic buckling modes and the magnetic moment of the system gives rise to several distinct phases, with transitions between them governed by external fields and exhibiting either first- or second-order character. We construct a general phase diagram featuring multicritical and tricritical points alongside a triple point surrounded by a region of cascaded magnetic hysteresis. 
We also investigate the effects of anomalous elasticity, which shifts the phase boundaries by an amount exhibiting power-law scaling with system size and temperature, and yields a power-law temperature dependence of the coercive magnetic field.
\end{abstract}

\date{\today }

\maketitle


Two-dimensional (2D) crystalline materials realize physical membranes whose existence was long questioned, since thermal fluctuations were believed to destroy long-range order in two dimensions (the Mermin--Wagner theorem). The discovery of graphene \cite{Novoselov2004,Novoselov2005,Zhang2005} and related atomically thick materials \cite{Novoselov2012} demonstrated many thermodynamically stable 2D crystals with diverse properties \cite{2Dmat}. Their stability stems from competition between thermal fluctuations and anharmonic coupling between in-plane and out-of-plane flexural phonons (FP). The out-of-plane fluctuations are unusually strong because of the softness of the FP, $\omega_{\rm FP}(q)\propto q^2,$ and tend to destroy a flat membrane by driving it into the crumpled phase \cite{bookNelson}; the anharmonicity suppresses fluctuations and is thus key to stability.

Anharmonicity admits a field-theoretic description developed long before the emergence of 2D materials (see \cite{bookNelson}). The key issue is the anomalous elasticity of crystalline membranes~\cite{Nelson1987}, with the remarkable consequence of a {\it crumpling transition}, characterized by a critical index $\eta,$ from a flat to a crumpled phase with increasing temperature \cite{Aronovitz1988,Paczuski1988,David1988,Aronovitz1989,Guitter1989,Doussal1992}. The discovery of 2D flexible materials sparked substantial interest in crystalline membranes \cite{Kats2014,Gornyi2015,Gornyi2016,Burmistrov2016,Kosmrlj2017,Burmistrov2018a,Burmistrov2018b,Saykin2020,Coquand2020,Mauri2020,Mauri2021,Burmistrov2022Emergent,Kokovin2024Narrowing}.
An effective probe of anomalous elasticity is mechanical force: a uniaxial compressive stress drives the membrane towards the Euler {\it buckling transition} \cite{Euler1744,Landau1970}, actively studied in nanomechanical systems, particularly nanotubes (see e.g., Refs.~\cite{Bonis2018,Barnard2019,Erbil2020,Wang2021}).

The discovery of 2D magnetism in CrI$_3$ \cite{Huang2017LayerDependent} and Cr$_2$Ge$_2$Te$_6$  \cite{Gong2017Discovery} gave a new impetus~\cite{Ren2023StrainEngineering,Coraux2026}. The interaction between flexural modes and magnetic degrees of freedom should lead to new physics, insufficiently studied even at a basic level, especially regarding anomalous elasticity. Early studies of magnetoelasticity in 3D materials and thin shells suggest a nontrivial character of magnetoelastic interaction. Already in the pioneering works \cite{Dandoloff1995,VillainGuillot1995,Saxena1998,Benoit1998} rich physics has been demontrated including shrinking of a cylinder-shaped magnetized sample  \cite{Dandoloff1995,VillainGuillot1995} and propagation of magnetoelastic solitons \cite{Saxena1998}. Later, skyrmion solutions were found for some special cases \cite{CarvalhoSantos2012}, and curvature was shown to induce effective anisotropy and Dzyaloshinskii--Moriya-like terms \cite{Gaididei2014,Streubel2016,Sheka2021,Makarov2022}. The interplay of topological defects with curvature \cite{Kravchuk2012,Bichs2025,MirandaSilva2022,Fraerman2023} and stabilization of long-range magnetic order by magnetoelastic interaction in ferromagnetic polycrystals \cite{Fraerman2025} were also studied. In addition, a spontaneous deformation of a flexible ferromagnetic ribbon induced by intrinsic Dzyaloshinskii--Moriya interaction was predicted \cite{Yershov2019} and buckling of a spinfull membrane was discussed for a special spin-elastic interaction \cite{GarciaValladares2023}. Still, anomalous elasticity effects on the magnetic properties of 2D materials have not been discussed so far.

In this Letter we fill this gap by demonstrating that a natural coupling (due to local anisotropy) between elastic buckling modes and the magnetic moment of a 2D flexible crystalline material (or an elastic nanotube) leads to a striking modification of the standard spin-reorientation transition, producing several distinct phases separated by transition lines which are governed by external fields and are either first- or second-order in character.  
We show that external stress can tune the magnetic hysteresis from ferromagnet-like to antiferromagnet-like, exhibiting the so-called cascade hysteresis (see Ref.~\cite{Tang2026Cascade} and references therein). We discuss how anomalous elasticity manifests itself in a power-law scaling of the transition lines with temperature and system size, controlled by the critical index $\eta$.

\begin{figure}[t!]
\includegraphics[width=0.9\linewidth]{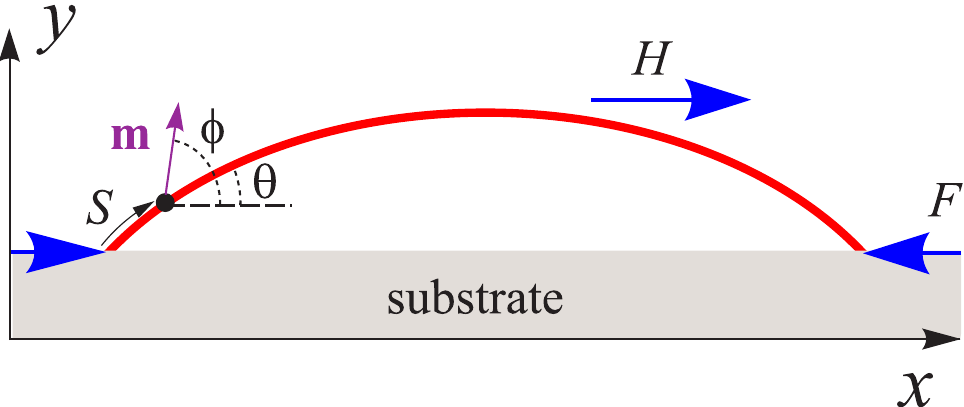}
\caption{\label{Fig-nanoribbon}   Side view of a magnetic rectangle flake  of length $L$ (along $x$ axis) and width $W \leqslant L$ (along $z$ axis)  undergoing  uniaxial buckling in the $y$-direction controlled by the  action of an elastic force $F$ and a magnetic field $H$ applied along the $x$-axis. A magnetic moment $\mathbf m=(\cos \phi, \sin \phi)$ and bending angle $\theta$  change with the coordinate $S$   along the flake ($0<S<L$).  
}
\end{figure}

\noindent\textsf{\color{blue} The model.} We develop a general theory for a flexible magnetic system buckled under external forces. For maximum generality, we consider a flexible magnetic rectangular flake of width $W$ and length $L$, where the limits $W \to 0$, $W \ll L$, and $W = L$ correspond to a nanotube, a narrow nanoribbon, and a two-dimensional (2D) elastic material, respectively. The total free energy of the flake is the sum of elastic and magnetic contributions, $\mathcal{F} = \mathcal{F}_{\mathrm{el}} + \mathcal{F}_{\mathrm{mag}}$. We focus on the Euler buckling instability corresponding to bending along the $y$ axis (see Fig.~\ref{Fig-nanoribbon}), which reduces the problem to a one-dimensional one for any ratio of $L$ to $W$. To be specific, we consider a nanoribbon and characterize its elastic degree of freedom by the bending angle $\theta(S)$, where $S$ is the arclength coordinate along the nanoribbon.

The elastic part of the free energy is given by
\begin{equation}
\frac{\mathcal{F}_{\mathrm{el}}}{W} = \int_{0}^{L} dS \Bigl [\frac{\varkappa}{2} \Bigl (\frac{d\theta}{dS}\Bigr )^2 + F\cos \theta \Bigr ],
\label{eq:fe:el:1d}
\end{equation}
where $\varkappa$ is the bending rigidity and $F \geqslant 0$ is the external compressive force applied to the nanoribbon edges along the $x$ axis. 
Crucially, anomalous elasticity implies that $\varkappa$ is not constant, instead exhibiting power-law scaling~\cite{Aronovitz1988,David1988,Aronovitz1989,Kosmrlj2016}:
\begin{equation}
\varkappa \sim \varkappa_0 \left(L/L_*\right)^\eta .
\label{eq:kappa_scaling}
\end{equation}
Here $\varkappa_0$ is the bare bending rigidity and $\eta \approx 0.795 \pm 0.01$~\cite{Troster2013}. The Ginzburg length $L_* \sim \varkappa_0/\sqrt{T Y}$ is controlled by the temperature $T$ and the 2D Young's modulus $Y$. 
At room temperature, typically $L_* \approx 10~\mathrm{nm}$, meaning realistic 2D material samples fall within the anomalous scaling regime of Eq.~\eqref{eq:kappa_scaling}.

We assume Neumann boundary conditions, $\theta'(0) = \theta'(L) = 0$, corresponding to torque-free nanoribbon ends~\cite{Landau}. The bending angle relates to the out-of-plane height $y(S)$ via $dy/dS = \sin \theta$. Assuming the nanoribbon edges remain pinned to the substrate ($x$--$z$) plane, $y(0) = y(L) = 0$, we minimize $\mathcal{F}_{\mathrm{el}}$ subject to the constraint
\be
\int_0^L dS \sin\theta = 0.
\label{eq:constrain0}
\ee
In the absence of magnetic degrees of freedom, the flake undergoes an Euler buckling instability from the flat state ($\theta = 0$) to a buckled profile,
\be
\theta(S) = \sum_{n} \theta_n \cos\left (\pi n s\right)
\label{eq:thetan}
\ee
for $F > F_{\mathrm{b}} = \pi^2 \varkappa/L^2$. Here
$s=S/L$ and summation runs over $n = 1, 3, 5, \dots$ due to Eq.~\eqref{eq:constrain0}. While the exact profile $\theta(S)$ is expressible in terms of elliptic integrals~\cite{timoshenko1961theory}, a single-mode approximation, $\theta(S) \approx \theta_1 \cos(\pi s)$, accurately describes the buckling transition for moderate $F$ (see Ref.~\cite{seide1975small} and the Supplemental Material).

The nanoribbon magnetization is described by an in-plane ($x$--$y$) unit vector $\bm{m} = (\cos\phi, \sin\phi)$. The simplest magnetoelastic coupling arises from easy-axis anisotropy along the surface normal $\bm{n}$, given by $K[1 - (\bm{n}\bm{m})^2]$, where local anisotropy constant $K > 0$ acts as the magnetoelastic coupling. In a flat nanoribbon at zero field, $\bm{m} \parallel \bm{n}$. The strongest effect is therefore expected for a magnetic field $\bm{H}$ parallel to the $x$ axis, to which we restrict our analysis. The magnetic free energy, including the magnetoelastic interaction, then reads

\begin{equation}
\frac{\mathcal{F}_{\rm mag}}{W} =  \int_{0}^{L} dS \Bigl [\frac{A}{2} \Bigl (\frac{d\phi}{dS}\Bigr )^2 + K \cos^2 (\phi-\theta) - H \cos \phi  \Bigr ] .
\label{eq:fe:mag:1d}
\end{equation} 
Here, $A$ is the exchange constant. The magnetization angle $\phi$ satisfies Neumann boundary conditions, $\phi'(0) = \phi'(L) = 0$. For a flat nanoribbon ($\theta \equiv 0$), $\phi$ is spatially uniform, and the magnetic free energy~\eqref{eq:fe:mag:1d} describes second-order field-induced spin-reorientation transitions at $|H| = 2K$. These separate the saturated ferromagnetic states aligned parallel ($\phi = 0$ for $H > 2K$) or antiparallel ($\phi = \pi$ for $H < -2K$) to the $x$ axis from the unsaturated ferromagnetic state with $\phi = \phi_0 \equiv \arccos(H/2K)$ for $|H| < 2K$~\cite{Stoner1948,Horner1968,Belov1976}.

\begin{figure}[h!]
\centerline{\includegraphics[width=0.95\columnwidth]{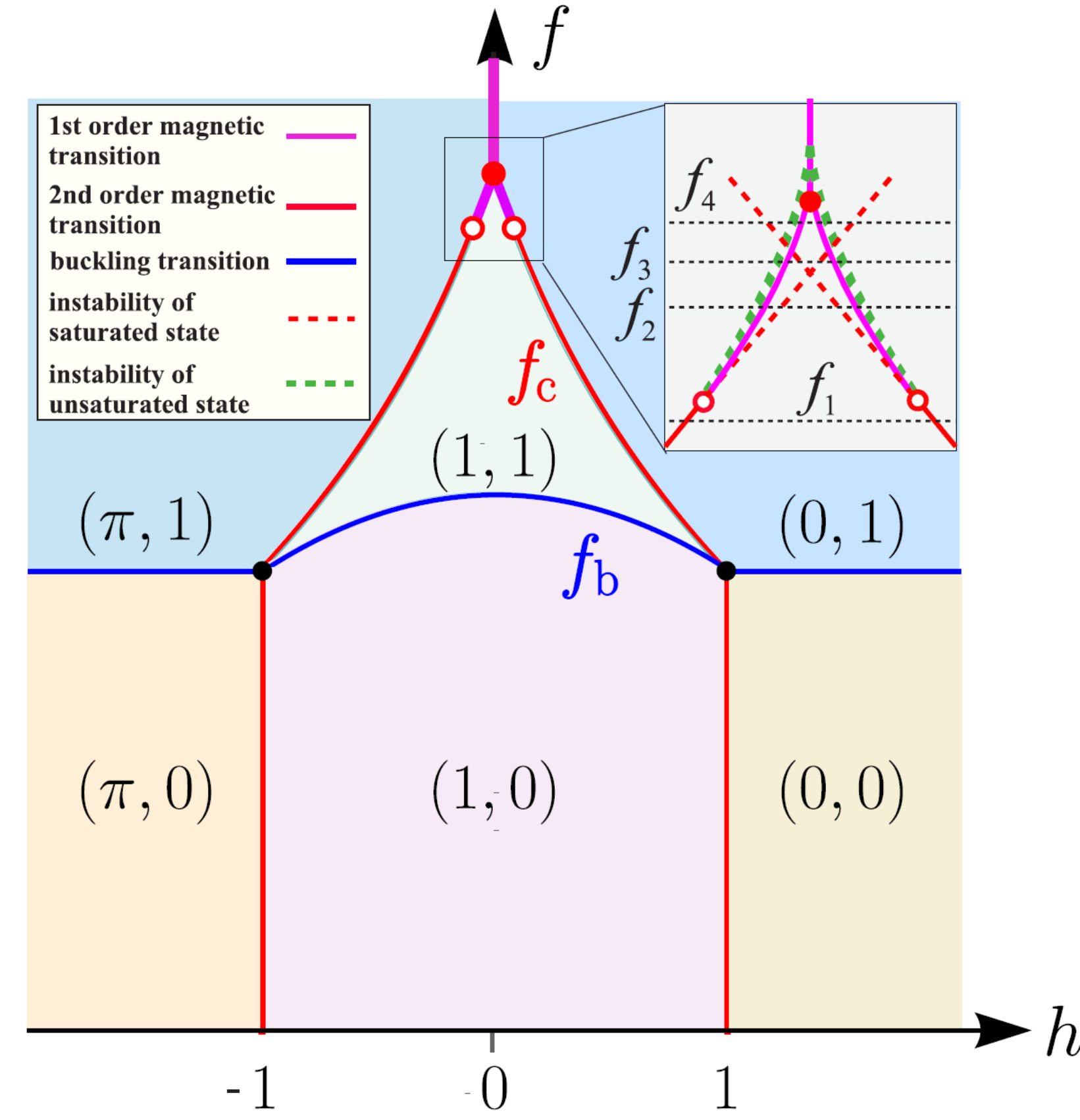}}
\caption{\label{Fig-Diagram}   Schematic diagram of different phases in the plane of dimensionless force $f= F/2K$  and magnetic field $h=H/2K.$
Phases are marked in a two-component way  $(\phi_0, \theta_1 ),$ where ``1''   in the first component stands for non-zero $\phi_0$ in the interval $0<\phi_0<\pi,$ while ``1'' in the second component denotes a phase with  non-zero $\theta_1.$ 
Blue thick lines are 2nd order buckling transition, red thick lines are 2nd order magnetic spin-reorientation transition.  Magenta thick lines are 1st order magnetic spin-reorientation transition.  Two empty curcles are end-points of the 2nd order transition lines.
There is a triple 
point at $h=0$ (marked by thick red dot), corresponding to intersection of three 1st-order lines.  The system demonstrates nontrivial hysteresis behavior near this point (see text and Fig.~\ref{Fig-hyster} below).  Inset shows a vicinity of the triple point. 
Hysteresis instability lines of saturated ($\phi_0=0$  and  $\phi_0=\pi$) and unsaturated ($0<\phi_0<\pi$) states are shown by dashed red and green curves, respectively. Dotted lines in the inset show different values of $f$ corresponding to different hysteresis loops shown in Fig.~\ref{Fig-hyster}.}
\end{figure}

\noindent\textsf{\color{blue}  Two-mode approximation.} Next, we develop a simple model that can be solved exactly. 
We will use the following dimensionles variables 
\begin{equation}
h= \frac{H}{2K} ,\quad f=\frac{F}{2K} , \quad 
\kappa  = \frac{\pi^2 \varkappa }{2 K L^2} ,\quad
a=\frac{\pi^2 A }{2 K L^2} .
\label{eq:dim_variables0} 
\end{equation}
Recall that $\kappa$ scales with $L$, $T$, and $F$ in accordance with Eq.~\eqref{eq:kappa_scaling}.

One can estimate the magnitude of the dimensionless parameter $\kappa$ using the parameters presented in Refs.~\cite{Gong2017Discovery,Huang2017LayerDependent,CrBr3_Kim2019,Wang2019Magnetic,Kvashnin2020Theory,CrPS4_Peng2020,CrCl3_Bedoya2021,FGT_Leon2022,Wu2023Bending,ACS2023Enhanced,Guzman2024FineTuning,Xie2024Probing,FGT_Bending_Zheng2024}.
For submicron flakes of 2D van der Waals magnetic materials, the inequality $\kappa \gg 1$ typically holds. For example, for a nanoribbon with length $L = 10~W = 100~\mathrm{nm}$, using realistic estimates $\varkappa_0 = 1~\mathrm{eV}$ and $K = 10^{-5}~\mathrm{J/m^2}$, we find that the dimensionless bending rigidity is very large, $\kappa \simeq 50$. Hence, it remains sufficiently large even for materials with larger $K$, so that below we assume that $\kappa \gg 1$. As for the parameter $a$, it can be large for a nearly isotropic magnetic material or small for materials with large values of $K$. For simplicity, we focus below on the case of a weak local magnetic anisotropy satisfying $K \ll A/L^2$ ($a \gg 1$), which ensures a spatially uniform magnetization angle, $\phi(s) = \phi_0$. Furthermore, we approximate the bending angle by retaining only the $n = 1$ term in Eq.~\eqref{eq:thetan}. Direct numerical analysis of the Euler–Lagrange equations presented below confirms that these approximations do not qualitatively alter the underlying physics even for the case of very small $a$ about $0.01$ (see Fig.~\ref{Fig-Numerics} below).

Within this approximation, the system reduces to two strongly coupled magnetic and elastic modes, $\phi_0$ and $\theta_1$. We now show that this minimal model captures rich physics, summarized in the phase diagram of Fig.~\ref{Fig-Diagram}.
Substituting $\phi=\phi_0$ and $\theta=\theta_1\cos(\pi s)$ into $\mathcal{F}_{\mathrm{el}} + \mathcal{F}_{\mathrm{mag}}$ yields the dimensionless free energy $\mathcal{W} = \mathcal{F}/(2KLW)$ as a function of $\phi_0$ and $\theta_1$ alone:
\be
\mathcal{W} = \frac{\kappa \theta_1^2}{4} + f \, J_0(\theta_1) - h \cos\phi_0 + \frac{\cos(2\phi_0) J_0(2\theta_1)}{4},
\label{eq:W}
\ee
where $J_0(z)$ is the Bessel function of the first kind. Minimizing $\mathcal{W}$ with respect to $\phi_0$ and $\theta_1$ for various $h$ and $f$ determines the equilibrium phases of the nanoribbon~\footnote{We do not consider strong nanoribbon deformations involving crossings; accordingly, we assume $|\theta_1| \lesssim 2.4$ (the first zero of $J_0$).}. Specifically, minimization with respect to $\phi_0$ gives two trivial solutions, $\phi_0 = 0$ and $\phi_0 = \pi$, corresponding to saturated magnetization with free energies
\begin{equation}
    \mathcal{W}_{0,\pi} = \mp h + \frac{\kappa\theta_1^2}{4} + \frac{J_0(2\theta_1)}{4} + f \, J_0(\theta_1).
    \label{eq:W0Pi}
\end{equation}
For $|h| < 1$, there is also a nontrivial solution, $\phi_0 = \arccos[h/J_0(2\theta_1)]$, describing an unsaturated state with optimized-in-$\phi_0$ free energy
\be
\mathcal{W}_{1} = \frac{\kappa\theta_1^2}{4} - \frac{1}{4} J_0(2\theta_1) - \frac{h^2}{2 J_0(2\theta_1)} + f \, J_0(\theta_1).
\label{eq:W1}
\ee
This nontrivial branch exists only within the interval $|h/J_0(2\theta_1)| < 1$, where it coexists with the $\phi_0 = 0$ and $\phi_0 = \pi$ solutions.

Next, we minimize $\mathcal{W}_0$, $\mathcal{W}_\pi$, and $\mathcal{W}_1$ with respect to $\theta_1$ and compare them to identify the global energy minimum across the $(f, h)$ plane. We label each phase using a two-component notation $(\phi_0, \theta_1)$, where ``1'' in the first entry denotes an 
unsaturated magnetization ($0 < \phi_0 < \pi$), and ``1'' in the second entry denotes a buckled state with nonzero $\theta_1$ (see Fig.~\ref{Fig-Diagram}).

\begin{figure*}[t]
\centerline{\includegraphics[width=\textwidth]{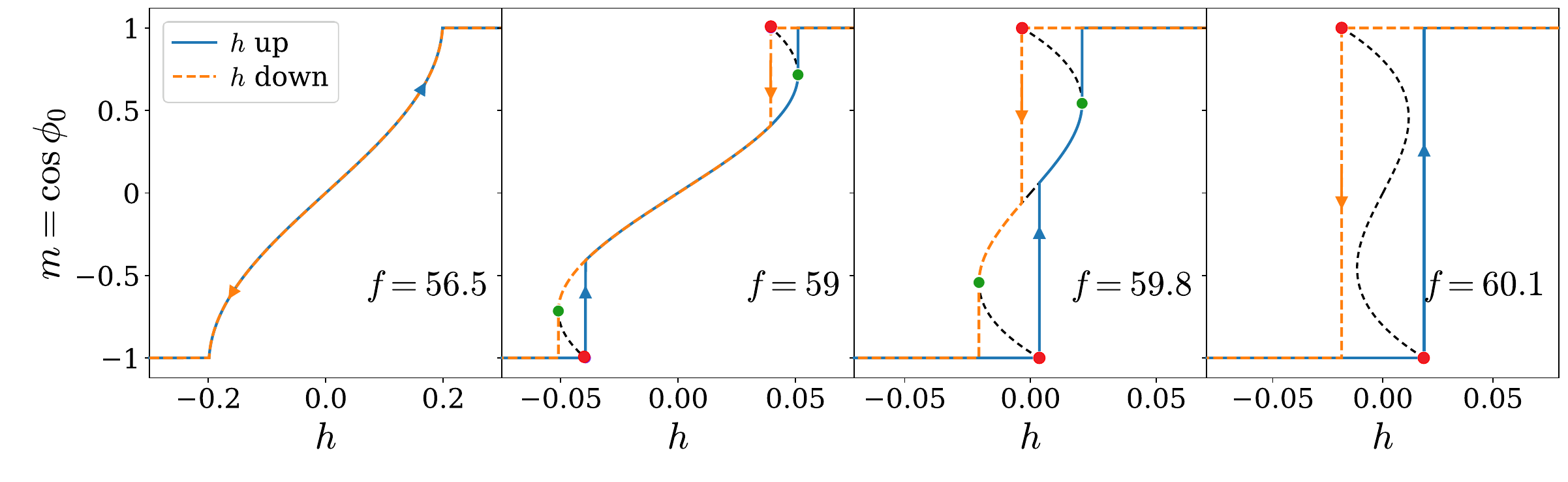}}
\caption{Dependence of the magnetization $m=\cos\phi_0$ on $h$ for $\kappa=50$ and different values of the compressive force $f$:  $f_1=56.5$, $f_2=59.0$, $f_3=59.8$, and $f_4=60.1$ (from left to right), corresponding to the dotted black lines in the inset of Fig.~\ref{Fig-Diagram}. Magnetic hysteresis appears for values of $f$ that cross the first-order transition lines ($f$ above emtpy circles in Fig.~\ref{Fig-Diagram}). The red and green dots indicate magnetization jumps occurring where these dashed lines intersect the corresponding instability boundaries in the inset of Fig.~\ref{Fig-Diagram}. The black dashed curve is magnetization of unsaturated state when it is unstable. Landscapes of energy \eqref{eq:W} corresponding to $f=56.5$, $59.0$, $59.8$, and $60.1$ are presented in the Supplementary material.   
}
\label{Fig-hyster}
\end{figure*}

\noindent\textsf{\color{blue} Phase diagram.} We begin with $|h| {<} 1$. Expanding $\mathcal{W}_1$ to fourth order in $\theta_1$ yields $\mathcal{W}_1(\theta_1) {-} \mathcal{W}_1(0) \approx (f_{\mathrm{b}} {-} f)\theta_1^2/4 {+} (f {-} 4 {-} 24h^2)\theta_1^4/64$.
Spontaneous buckling of the partially magnetized flake therefore occurs at the critical force
\be
f_{\mathrm{b}} = \kappa + 1 - 2h^2, \qquad |h|<1.
\label{eq:fb:def}
\ee
Minimizing over $\theta_1$ just above $f_{\mathrm{b}}$ gives
$\theta_1 \approx \sqrt{8(f{-}f_{\mathrm{b}})/(\kappa{-}3{-}26h^2)}$.
Thus, the transition between phases $(1,0)$ and $(1,1)$ (see Fig.~\ref{Fig-Diagram}) is of second order across the entire interval $|h| < 1$, provided $\kappa > 29$ (which ensures a positive denominator under the square root). The physical origin of the threshold value $29$ is explained below.
 For $\varkappa_0 = 1~\mathrm{eV}  $  and  $L =10 W= 100~\mathrm{nm},$ the corresponding characteristic force acting on the nanoribbon, $2K f_b(0) W$, is of the order of $10~\mathrm{pN}$.

As $f$ increases further above $f_{\mathrm{b}}$ at fixed magnetic field ($0 < h < 1$), $\theta_1$ grows until it reaches a critical value $\theta_{\mathrm{c}}$ at $f = f_{\mathrm{c}}$, where $h = J_0(2\theta_{\mathrm{c}})$. This marks the saturation transition $(1,1) \to (0,1)$. To determine $f_{\mathrm{c}}(h)$, we minimize $\mathcal{W}_0$ with respect to $\theta_1$ and solve for $f$ at $\theta_1 = \theta_{\mathrm{c}}$, obtaining the parametric equations
\begin{equation}
f_{\mathrm{c}} = \frac{\kappa \theta_{\mathrm{c}} - J_1(2\theta_{\mathrm{c}})}{2J_1(\theta_{\mathrm{c}})},
\qquad
h = J_0(2\theta_{\mathrm{c}}).
\label{eq:fc-h}
\end{equation}
Notably, $\theta_{\mathrm{c}}(h)$ is independent of $\kappa$ and depends solely on $h$ via $h = J_0(2\theta_{\mathrm{c}})$. The curve $f_{\mathrm{c}}(h)$ represents the spin-reorientation transition line of the coupled system, governed by $H = 2K_{\mathrm{eff}}$ with $K_{\mathrm{eff}} = K \int_0^1 ds \cos[2\theta(s)]$. Physically, finite bending reduces the effective anisotropy constant through the magnetoelastic coupling.

We now examine the behavior of $f_{\mathrm{c}}(h)$ near $h = 1$ where $\theta_{\mathrm{c}} \to 0$ as follows from Eq.~\eqref{eq:fc-h}. 
Expanding Eq.~\eqref{eq:fc-h} in $1-h\ll 1$ and $\theta_{\mathrm{c}}$, and eliminating $\theta_{\mathrm{c}}$, we obtain
$f_{\mathrm{c}} \approx \kappa {-} 1 {+} (3 {+} \kappa)(1{-}h)/8$.
Comparing this with the expansion of the critical buckling force, Eq.~\eqref{eq:fb:def},
$f_{\mathrm{b}} \approx \kappa {-} 1 {+} 4(1{-}h)$,
we find $f_{\mathrm{c}} > f_{\mathrm{b}}$ provided that
$\kappa > 29$.
Physically, this inequality ensures that the intermediate phase $(1,1)$ exists between phases $(1,0)$ and $(0,1)$. The opposite regime, $\kappa < 29$, will be discussed elsewhere. We also note that for $h > 1$, the critical buckling force is $f_{\mathrm{b}} = \kappa - 1$.

The phase boundaries $f_{\mathrm{b}}(h)$ and $f_{\mathrm{c}}(h)$ are shown in the phase diagram of Fig.~\ref{Fig-Diagram}, which exhibits three key features: (i) two tetracritical points at $(f = \kappa - 1, h = \pm 1)$, where second-order transition lines intersect; (ii) tricritical end points (open circles in Fig.~\ref{Fig-Diagram}) along $f_{\mathrm{c}}(h)$, above which the second-order transitions become first-order (analyzed below); and (iii) a triple point where three first-order transition lines meet, giving rise to hysteretic behavior as shown below.

\noindent\textsf{\color{blue} First-order transitions at low $h$.}
In the second-order transition described above, $\mathcal{W}_0(\theta_1)$ and $\mathcal{W}_1(\theta_1)$ were compared at $\theta_1=\theta_{\rm c}(h)$ along the curve $f=f_{\rm c}(h)$, where both possess a minimum. For sufficiently small $h$, however, the second derivative of $\mathcal{W}_1(\theta_1)$ with respect to $\theta_1$ changes sign at $\theta_{\rm c}$. Technically, this stems from the term $h^2/2 J_0(2\theta_1)$ in $\mathcal{W}_1$, see Eq.~\eqref{eq:W1}: although it is small ($\propto h$) near the transition line where $J_0(2\theta_1)$ reaches $h$, its sharp dependence on $\theta_1$ causes its second derivative to diverge as $1/h$, driving $\mathcal{W}_1''|_{\theta_1=\theta_{\rm c}}=0$ at a critical field $h=h_{\mathrm{tc}}$. Differentiating Eq.~\eqref{eq:W1} twice with respect to $\theta_1$, using Eq.~\eqref{eq:fc-h}, and setting the result to zero yields the implicit equations determining $h_{\mathrm{tc}}(\kappa)$:
\color{black}
\begin{gather}
   \kappa{=}\kappa_{\mathrm{tc}}(\theta){=}
\frac{2 J_1(\theta) [J_0^2(2\theta){+}4J_1^2(2\theta)]{-}J_0(\theta)J_0(2\theta) J_1(2\theta)}{\theta J_0(2\theta) J_2(\theta)},\notag \\
h_{\mathrm{tc}}= J_0(2\theta) .
\label{eq:h1-kappa-c}
\end{gather}
The function $\kappa_{\mathrm{tc}}(\theta)$ exhibits the asymptotic behavior $\kappa_{\mathrm{tc}} \approx 29- \theta^2/3 + 1489\, \theta^4/288 $ for $\theta \to 0 $ and $\kappa_{\mathrm{tc}} \approx 5.4/(\theta_0 -\theta)$ for $\theta \to \theta_0 $, where $\theta_0 \approx 1.2$ is half the first zero of the Bessel function, $J_0(2\theta_0)=0$~\footnote{Notably, $\kappa_{\mathrm{c}}(\theta)$ is nonmonotonic at small $\theta$; consequently, as $\kappa_{\mathrm{c}} \to 29$, $\theta$ and $h_{\mathrm{tr}}$ approach $0.25$ and $J_0(0.5) \approx 0.94$, respectively.}. 
For $\kappa \to \infty $, Eq.~\eqref{eq:h1-kappa-c} yields the asymptotic behavior $h_{\mathrm{tc}} \approx {5.6}/{\kappa} + {93.6}/{\kappa^2}$.

The sign change of $\mathcal{W}_1^{''}(\theta_{\rm c})$ implies that for $h<h_{\mathrm{tc}}$, the minimum of $\mathcal{W}_1$ 
is reached at some $\theta_1= \theta_{1}^{<} < \theta_c$. Accordingly, the transition to the $(0,1)$ phase occurs at a force slightly exceeding $f_{\mathrm{c}}$, where the minimum of the saturated-phase free energy $\mathcal{W}_0$ (located at $\theta_1^{>}>\theta_{\mathrm{c}}$) becomes equal to the minimum of $\mathcal{W}_1$, i.e., $\mathcal{W}_1(\theta_1^{<})=\mathcal{W}_0(\theta_1^{>})$. Thus, the $(1,1) \to (0,1)$ transition becomes a first-order transition (see Fig.~\ref{Fig-Diagram}). The magnitudes of $\theta_1^{</>}$ and the critical force $f_1(h)$ are determined by
\be
 \mathcal{W}_0'(\theta_1^{>})=\mathcal{W}_1'(\theta_1^{<})=  \mathcal{W}_0(\theta_1^{>})-\mathcal{W}_1(\theta_1^{<})=0 . \label{eq:1-type-conditions}
\ee
An analysis of Eqs.~\eqref{eq:1-type-conditions} (see the Supplemental Material) shows that the first- and second-order transition curves meet tangentially at the tricritical point: $\left(d \left[ f_{\mathrm{c}}(h) -f_1(h)\right]/dh\right)_{h=h_{\mathrm{tc}}}=0$. For $h<h_{\mathrm{tc}}$, the curve $f_{\mathrm{c}}(h)$ marks the spinodal instability of the saturated state with $\phi_0=0$ (see the red dashed curves in Fig.~\ref{Fig-Diagram}). For $h \lesssim h_{\mathrm{tc}}$, the two curves separate quadratically as $f_1(h) - f_{\mathrm{c}}(h) \approx Q_{\mathrm{tc}}(h_{\mathrm{tc}}-h)^2$ for $(h_{\mathrm{tc}}-h) \ll h_{\mathrm{tc}}$, where the cumbersome analytical expression for $Q_{\mathrm{tc}}$ is presented in the Supplemental Material.

From Eq.~\eqref{eq:1-type-conditions}, the maximum deviation of $f_1$ from $f_{\mathrm{c}}$ occurs at $h=0$, where $f_1(0) \approx 1.2 \kappa$, $f_{\mathrm{c}}(0) \approx 1.2 \kappa - 0.52$, and $f_{\mathrm{b}}(0) = \kappa +1$. The corresponding values of $\theta_1$ at the transition point are given by $\theta_1^>\approx 1.2+ 1.35/\kappa$ and $\theta_1^<\approx 1.2- 1.35/\kappa$ for $h=0$. All essential points and phase boundaries of the phase diagram depend on the dimensionless bending rigidity $\kappa$, which, as noted earlier, exhibits anomalous scaling with $L$  and $T$: $\propto L^{-2+\eta} T^{\eta/2}$. In particular, power-law temperature dependence leads to a jump in the entropy across the first-order transition lines.

\noindent\textsf{\color{blue} Hysteresis.}
As usual, first-order transitions give rise to hysteresis when the magnetic field is swept (see Fig.~\ref{Fig-hyster}). A distinctive feature of the present system is a triple point formed by the intersection of three first-order transition lines (the bold red dot in Fig.~\ref{Fig-Diagram}). To construct the hysteresis loops, we introduce, in addition to $f_{\mathrm{c}}(h)$ and $f_{\mathrm{1}}(h)$, a third curve, $f_{\mathrm{i}}(h)$, which marks the instability of the unsaturated state.
Setting the first and second derivatives of the unsaturated-state free energy to zero, $\mathcal{W}_1'=\mathcal{W}_1''=0$, yields this instability line in parametric form:
\begin{equation}
\begin{aligned}
f_{\mathrm{i}}(\theta)&{=}\frac{\kappa J_0(2\theta)[\theta J_0(2\theta){-}J_1(2\theta)] {+} 2 J_1^2(2\theta) [\theta \kappa {+} J_1(2\theta)]}{2 J_1(\theta) [J_0^2(2\theta){+}2J_1^2(2\theta)]{-}J_0(\theta) J_0(2\theta) J_1(2\theta)},
\\
 h^2_{\mathrm{i}}(\theta)&{=}\frac{J_0^3(2\theta) [2 J_0(2\theta) J_1(\theta){-} J_0(\theta) J_1(2\theta) + \theta \kappa J_2(\theta)]}{4 J_1(\theta) [J_0^2(2\theta){+}2J_1^2(2\theta)]{-}2J_0(\theta) J_0(2\theta) J_1(2\theta)}.
\end{aligned}
\label{eq:fh-ins}
\end{equation}
This instability line is shown as the green dashed curve in the inset of Fig.~\ref{Fig-Diagram}.

A straightforward numerical analysis of Eq.~\eqref{eq:W} reveals either one or two hysteresis loops depending on the value of $f$ (see the inset of Fig.~\ref{Fig-Diagram} and Fig.~\ref{Fig-hyster}). Notably, as illustrated in Fig.~\ref{Fig-hyster}, these two hysteresis loops merge into a single loop as $f$ increases. Using Eqs.~\eqref{eq:h1-kappa-c} and \eqref{eq:fh-ins}, one finds that the coercive magnetic field scales as $h_{\mathrm{coer}} \propto 1/\kappa(L)$. Taking anomalous elasticity into account, cf. Eq.~\eqref{eq:kappa_scaling}, this implies a nontrivial temperature dependence of the coercive magnetic field, $h_{\mathrm{coer}} \propto T^{-\eta/2}$. Although the crumpling transition in flexible 2D materials is not experimentally realized due to its unphysically high transition temperature, $\simeq 4\pi\eta\varkappa_0$, the nonanalytic temperature behavior of $h_{\mathrm{coer}}$ is a direct consequence of this underlying transition. 
Similar hysteretic behavior of the magnetization and buckling angle can be observed as a function of the compressive force $f$.

\noindent\textsf{\color{blue} Beyond two-mode approximation.} The analysis above relies on the assumption $a \gg 1$, which enforces a spatially uniform magnetization. Physically, however, magnetoelastic coupling dictates that bending induces a spatial modulation of $\phi$.
The simplest way to capture this effect is 
to include a first harmonic $\phi_1$ via the ansatz $\phi(s) = \phi_0+\phi_1\cos(\pi s)$. 
The dimensionless free energy then takes the form, cf. Eq.~\eqref{eq:W},
\begin{gather}
 \mathcal{W} = \frac{\kappa \theta_1^2}{4} +f  J_0(\theta_1)  +\frac{a \phi_1^2}{4} +\frac{1}{4} \cos(2\phi_0) J_0(2\theta_1-2\phi_1) \notag \\
-h \cos\phi_0 J_0(\phi_1) .
\label{eq:F:lambda:s}
\end{gather}
To obtain analytical expressions for $f_{\mathrm{b}}(h)$ and $f_{\mathrm{c}}(h)$, it suffices to expand Eq.~\eqref{eq:F:lambda:s} in $\phi_0$, $\phi_1$, and $\theta_1$ up to fourth order (see the Supplemental Material). 
A standard stability analysis of the quadratic terms in Eq.~\eqref{eq:pert:full:111} yields the buckling instability boundary:
\begin{equation}
f_{\mathrm{b}} = \kappa - \begin{cases} \frac{|h|+a}{|h|-1+a} , & \quad |h|\geqslant 1 , \\
\frac{(h^2+a)(2h^2-1)}{a+1-h^2}, & \quad |h|<1  .
\end{cases}
\end{equation}
Including the fourth-order terms reveals a multicritical point at $|h|=1$ and $f=\kappa-(1+a)/a$. For $\kappa>(1+a)/a+[28(1+a)^4-16(1+a)^2+3]/a^4$, this multicritical point is a tetracritical point where four second-order transition lines intersect. For $1-h\ll 1$, the second-order transition line between phases $(1,1)$ and $(0,1)$ is given explicitly by
\begin{equation}
f_{\mathrm{c}}{=}\kappa{-}\frac{1{+}a}{a} 
{+}\frac{(\kappa{+}3)a^4  
{+}15 a^3{+}12 a^2{+}4a{-}3}{2a^2[4(1{+}a)^2{-}1]}(1{-}h) .    
\end{equation}
A finite value of $a$ does not qualitatively alter the phase diagram; we present the phase diagram for $a=10$ and $\kappa=50$ in the Supplemental Material.

\noindent\textsf{\color{blue} Numerics based on the EL equations.} A rigorous analysis of the model requires solving the EL equations,
\begin{equation}
\begin{split}
-\varkappa \theta'' & - K \sin(2\theta-2\phi) -F \sin \theta+\lambda\cos\theta  =0 ,\\
- A \phi'' & +K \sin(2\theta-2\phi) +H \sin \phi =  0 ,
\end{split}
\label{eq:EL:b}
\end{equation}
where we have supplemented the free energy with a Lagrange multiplier term, $\mathcal{F}_\lambda=\lambda \int_0^LdS \sin\theta$, to enforce the constraint~\eqref{eq:constrain0}. We solve Eqs.~\eqref{eq:EL:b} numerically for $\kappa=50$, $f=59$, and $h=0.02$, where the phase diagram in Fig.~\ref{Fig-Diagram} predicts the $(1,1)$ phase. The resulting profiles $\theta(s)$ and $\phi(s)$ for $a=0.01$ are shown in Fig.~\ref{Fig-Numerics}. Both profiles are nontrivial and are well approximated by single-harmonic functions, with amplitudes $\theta_1$, $\phi_0$, and $\phi_1$ close to those obtained from the approximate free energies~\eqref{eq:W} and~\eqref{eq:F:lambda:s}. These results confirm that our analytical approach captures both the qualitative and quantitative behavior with sufficient accuracy.
For $a \to \infty$, i.e., under the assumption $\phi(s) = \phi_0$, the EL equation for $\theta(s)$, cf. Eq.~\eqref{eq:EL:b}, can be integrated exactly (see the Supplemental Material). Again, the exact analytical solution exhibits good overlap with the two-mode approximation.

\begin{figure}[t]
\centerline{\includegraphics[width=0.95\columnwidth]{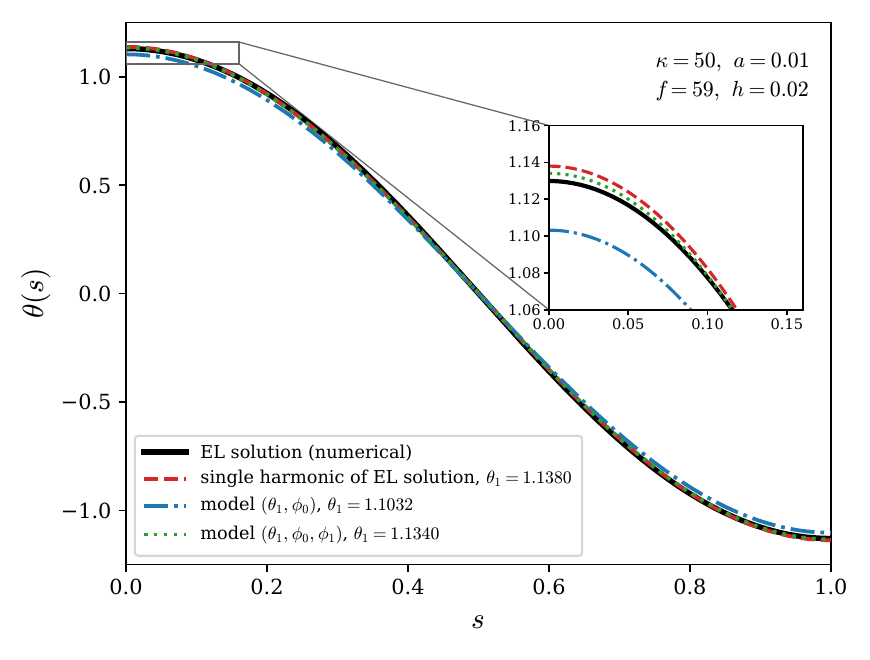}}
\centerline{\includegraphics[width=0.95\columnwidth]{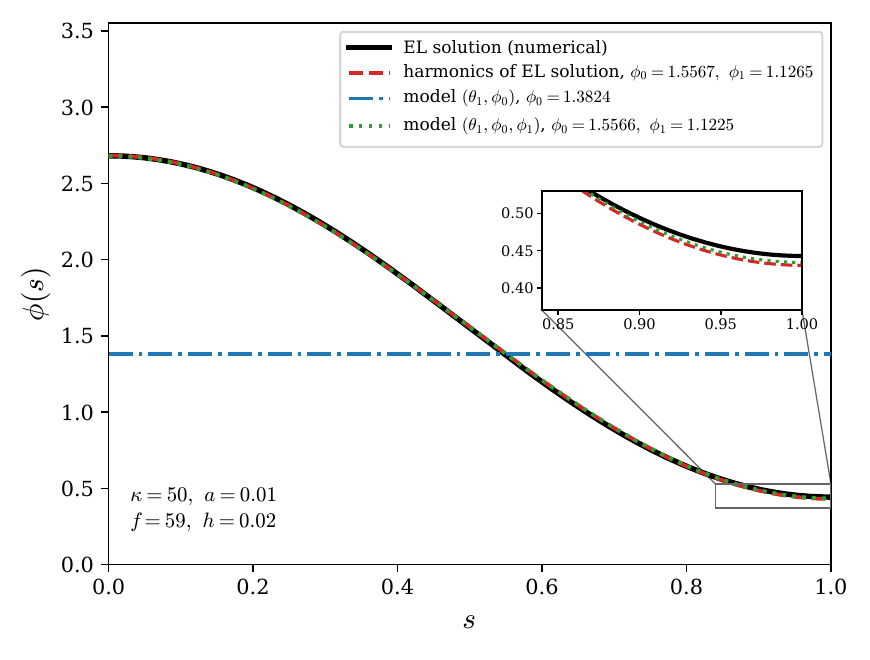}}
\caption{\label{Fig-Numerics} Comparison of the numerical solutions of the EL equations with the harmonic approximations for $\kappa=50$, $f=59$, $h=0.02$, and $a=0.01$.
}
\end{figure}

\noindent\textsf{\color{blue} Conclusions.} We study the response of an atomically thin flexible magnetic system (a nanotube, nanoribbon, or 2D membrane) to external fields, focusing on the critical behavior arising from anomalous elasticity and the interplay between the Euler buckling and spin-reorientation transitions. We show that even the simplest magnetoelastic coupling due to easy-axis anisotropy produces a rich phase diagram in the plane of uniaxial compressive force and magnetic field. Our main results are as follows: (i) second-order transition lines terminate at tricritical points, beyond which they become first-order; (ii) three first-order transition lines intersect at a triple point, near which two magnetic hysteresis loops merge into one; and (iii) all phase boundaries as well as tricritical and triple points, exhibit anomalous scaling with system size and temperature,  governed by the critical exponent of the crumpling transition. 
 Our findings may provide a basis for magneto-mechanical actuators and switches, in which an applied magnetic field or mechanical load drives transitions between distinct buckled or unbuckled, saturated or unsaturated magnetic states. It may also be relevant to solid-state caloric devices that exploit the entropy changes accompanying  field- and force-induced first-order transitions for cooling or heat pumping.

As an outlook, coupling between flexural phonons and low-energy magnons~\cite{deJongh1974Experiments,Joshua1998Magnon,Lee2007Amperean,Shen2016Evidence,Kimchi2018Scaling,Murayama2022Universal,Xiang2024Giant,Guchhait2024Magnetic,Matsumoto2024Quantum,Tang2026Cascade} may generate additional nontrivial power-law behavior in both elastic and magnetic properties.

\noindent\textsf{\color{blue}Acknowledgements} 
The work of V.Yu.K and  K.A.M  was carried out with financial support from the Russian Science Foundation (grant No. \href{https://rscf.ru/en/project/25-12-00212/}{25-12-00212}), 
The work  of  I.S.B.  was funded in part by Basic research program of HSE under Grant No. HSE-BR-2025-57. K.A.M. acknowledges the hospitality during the “Student School on Theoretical Physics 2025” at Landau Institute for Theoretical Physics.
During the preparation of this work, the authors used Claude (Anthropic) for language editing, assistance with analyses of the phase diagram, and for preparation of figures. The authors reviewed and edited all output and take full responsibility for the content of the publication.

\bibliography{biblio-elasticity-f}

\clearpage
\setcounter{secnumdepth}{2}
\setcounter{section}{0}
\setcounter{subsection}{0}
\setcounter{equation}{0}
\setcounter{figure}{0}

\renewcommand{\thesection}{S\arabic{section}}
\renewcommand{\thesubsection}{S\arabic{section}.\arabic{subsection}}
\renewcommand{\theequation}{S\arabic{equation}}
\renewcommand{\thefigure}{S\arabic{figure}}

\renewcommand{\theHsection}{S\arabic{section}}
\renewcommand{\theHsubsection}{S\arabic{section}.\arabic{subsection}}
\renewcommand{\theHequation}{S\arabic{equation}}
\renewcommand{\theHfigure}{S\arabic{figure}}

\onecolumngrid
    \begin{center} 
    {\bf \large ONLINE SUPPORTING INFORMATION}\\
    {\bf Interplay of buckling and spin-reorientation transitions in two dimensional flexible  materials}
\end{center}

\vspace{0.5cm}
\begin{center}
 In this notes we present (i) the exact analytical solution for the model with $a\to \infty$; (ii) analysis of the first order transition; (iii) figures for the free energy landscapes; (iv) details on four order expansion of the free energy.
\end{center}

\section{Exact solution for $a\gg 1$}

\subsection{Transition line between phases $(1,1)$ and $(1,0)$}
In this section, we obtain an exact solution that allows us to find the transition line between the phases $(1,1)$ and $(0,1)$ for $h<1$ in the limit $A/L^2 \gg K$ ($a \gg 1$) assuming that   the magnetic moment is homogeneous,  $\phi(s) = \phi_0 ={\rm const}$ and using the following expression for the dimensionless free energy $\mathcal W$:
\be
\mathcal W=\int_0^1 ds \left[ \frac{\kappa}{2 \pi^2}\left( \frac{d\theta}{ d s}\right)^2 + f\cos \theta -h \cos \phi_0 + \frac{1}{2} \cos^2 (\phi_0 -\theta) + \lambda \sin \theta  \right]
\label{eq:dim_F}
\ee
The transition between the phases $(1,1)$ and $(0,1)$ occurs at some critical value of the force $f_{\rm c}=f_{\rm c}(h),$ which is greater than the critical  buckling force,
\be f_{\rm b}(h)= \kappa +1- 2 h^2,
\label{eq:fb}
\ee leading to bending of the partially magnetized membrane, i.e., to the transition from the phase $(1,0)$ to the phase $(1,1).$ At $f=f_{\rm c},$ the buckled membrane undergoes  transition into the fully magnetized state $(0,1)$, corresponding to $\phi_0\equiv 0.$ For $\phi_0= 0,$ expression \eqref{eq:dim_F} simplifies to \be
\mathcal W_0=\int_0^1 ds \left[ \frac{\kappa}{2 \pi^2}\left( \frac{d\theta}{ d s}\right)^2 + f\cos \theta  + \frac{1}{2} \cos^2 \theta + \lambda \sin \theta  \right]
\label{eq:dim_F0}
\ee    
(we have discarded the $s-$independent term $-h$). Minimization with respect to function $\theta(s),$ yields 
\be
\frac{\kappa}{\pi^2}  \theta'' +f \sin \theta +\frac12\sin(2\theta)=0.
\label{eq:diff-theta}
\ee
The solution of this equation is expressed in terms of the incomplete elliptic integral of the first kind $F(x,y)$:  
\aleq{
\frac{\pi (1-s) }{\sqrt \kappa}&=\int_{ -\theta_0}^{\theta}  \frac{d\theta}{\sqrt{(f+\cos x)^2- (f+\cos\theta_0)^2}}
\\
&=\frac{1}{\sqrt{f+\cos\theta_0}} F\left(\pi - \arccos\left[\cot\left(\frac{\theta_0}{2}\right)\tan\left(\frac{\theta}{2}\right)\right],\frac{(1-\cos \theta_0) (2 f +\cos \theta_0 -1)}{4(f+\cos \theta_0)} \right).
\label{eq:s-theta}
}
 Solution $\theta(s)$ defined  by Eq.~\eqref{eq:s-theta} is asymmetric with respect to $s=1/2,$ 
\be \theta(1-s)= -\theta(s), \label{eq:assymetry-condition} \ee 
and equals $\theta_0$ at $s=0$ and $-\theta_0$ at $s=1.$ Therefore, it automatically obeys the constraint  
\be
\int_0^1 \sin \theta~ ds=0,
\label{eq:int-sin}
\ee
imposed by the condition $\partial \mathcal W_0/\partial \lambda=0.$ 
The angle $\theta_0$ is controlled by the external force and can be found from Eq.~\eqref{eq:s-theta} by setting $s=0,~\theta=\theta_0$:
\be
\frac{\pi}{\sqrt \kappa}=\frac{2}{\sqrt{f+\cos\theta_0}} K\left( \frac{(1-\cos \theta_0) (2 f +\cos \theta_0 -1)}{4(f+\cos \theta_0)}\right).
\label{eq:theta0-f}
\ee
Here, we used the identity $F(\pi,y)=2K(y),$ where $K(y)$ is the complete elliptic integral of the first kind. Taking the limit $\theta_0 \to 0,$ we get $f=\kappa-1.$ 
At this value of the field, the transition between the phases $(0,0)$ and $(0,1)$ occurs at $h>1$ (See Fig.~\ref{Fig-Diagram} of the main text). For $f$ below this value, the membrane is flat, so that $\theta_0=0.$ Slightly above this value, in the phase $(0,1)$, we get
\be
\theta_0\approx \sqrt{\frac{8(f- \kappa +1)}{3+ \kappa}}.
\ee

\begin{figure}[h!]
\includegraphics[width=0.45\textwidth]{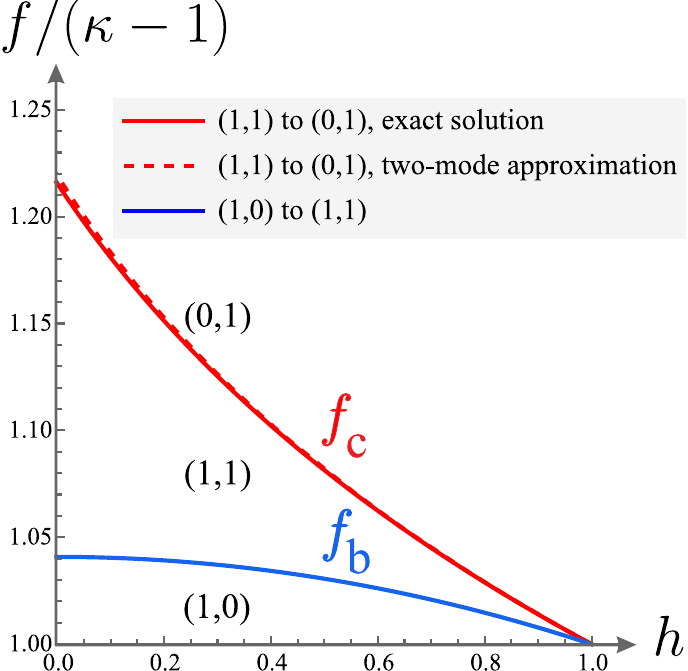}
\caption{\label{Fig-Comparison}    Transition lines  between different phases for  $\kappa=50$. Blue line describes the  transition between phases $(1,0)$ and $(1,1) $ which occurs at $f=f_{\rm b}(h) $ (see Eq.~\eqref{eq:fb}).
Red thick line describes transition 
between phases $(1,1)$ and $(0,1)$ which occurs at $f=f_{\rm c}(h).$ Dependence  $f_{\rm c}(h)$ for given $\kappa$ is implicitly determined by Eqs.~\eqref{eq:theta0-f}, \eqref{eq:h-cos2theta} and Eq.~\eqref{eq:exact}.
Dashed red line corresponds to approximate calculation  of  $f_{\rm c}(h)$ within two-mode approximation. 
}
\end{figure}

Let us now consider the case $h<1$ and  find the transition line between the phases $(1,1)$ and $(0,1)$ (see Fig.~\ref{Fig-Diagram}). At this line, the solution with $\phi_0=0$ becomes unstable. Expanding Eq.~\eqref{eq:dim_F} in $\phi_0$ up to the  second order, we obtain
\be
\mathcal W \approx \mathcal W_0+ \frac{\phi_0^2}{2} [h- \langle \cos (2\theta) \rangle] - \frac{\phi_0}{2} \langle \sin (2\theta) \rangle,
\label{eq:W0-dW}
\ee
where $\mathcal W_0$ is given by Eq.~\eqref{eq:dim_F0} and 
$\langle \cdots\rangle=\int_0^1 ds (\cdots).$
 The transition between the phases $(1,1)$ and $(0,1)$ occurs when the coefficient in front of $\phi_0^2$ changes sign.  As a first approximation, one can substitute in the factor   $ h- \langle \cos \theta \rangle$ in Eq.~\eqref{eq:W0-dW} the   solution at zero $\phi_0$ obeying  Eq.~\eqref{eq:diff-theta}. Within this approximation,   
 the transition line is found form the condition \be h= \langle \cos(2 \theta)\rangle, 
 \label{eq:h-cos2theta}
 \ee 
 where averaging is taken over the solution with $\phi_0=0.$
More accurate calculation taking into account  modification of $\theta$ due to small but finite $\phi_0$ leads to correction $\delta h$ in the r.h.s. of Eq.~\eqref{eq:h-cos2theta}: 
$h= \langle \cos(2 \theta)\rangle +\delta h.$
 As we will demonstrate below,   $\delta h$ is very small  
 in the considered case, $f \sim \kappa  > 29$  (with the relative correction to $\langle \cos (2\theta) \rangle$   about $10^{-3}$) and can be  neglected in the first approximation. Thus, below in this section, we  assume $\delta h=0$ and  use  Eq.~\eqref{eq:h-cos2theta} leaving calculation of $\delta h$ to the next section.

 Direct calculation yields
\aleq{
&\langle \cos(2 \theta)\rangle=\int_0^1 ds \cos(2 \theta)= \int_{-\theta0}^{\theta_0} \frac{d\theta \cos(2 \theta)   }{\theta'}
=  \frac{\sqrt \kappa}{\pi}\int_{-\theta0}^{\theta_0} \frac{d\theta~\cos(2\theta) }{\sqrt{(f+\cos \theta)^2- (f+\cos\theta_0)^2}}
\\
&=\frac{\sqrt \kappa}{\pi \sqrt{f+\cos^2(\theta_0/2)}}\left[
4\cos( {\theta_0}/{2} )(1+ 2 f +\cos\theta_0)
E(\rho)-
\frac{2(1+ 2 \cos\theta_0)}{\cos(\theta_0/2)} K(\rho)
- \frac{8 f}{\cos(\theta_0/2)}
\Pi(-\tan^2(\theta_0/2),\rho)
\right]. 
\label{eq:exact}
}
 Here,
 \be
 \rho=\left(\frac{1-2 f -\cos\theta_0}{1+2 f +\cos\theta_0}\right)\tan^2\left(\frac{\theta_0}{2} \right),
 \label{eq:rho}
 \ee
 $E(x)$ is the complete elliptic integral, $\Pi(x,y)$ is the incomplete elliptic integral of the third kind, and $f$ is related with $\theta_0$ by Eq.~\eqref{eq:theta0-f}.

Equations \eqref{eq:theta0-f}, \eqref{eq:h-cos2theta} and \eqref{eq:exact} yield in implicit form the dependence of $f_{\mathrm{c}}$ on $h$ for fixed $\kappa.$ This dependence is shown in Fig.~\eqref{Fig-Comparison} by the thick red line together with the dependence $f_{\rm b} (h)$ shown by the thick blue line. One can compare the exact value of $f_{\rm c}(h)$ with the result obtained within the two-mode approximation, which has only two degrees of freedom, $\theta_1$ and $\phi_0.$ Within such two-mode approximation, Eq.~\eqref{eq:dim_F0} becomes
\be
\mathcal W_0 = \frac{\kappa \theta_1^2}{4}+ f J_0(\theta_1) + \frac{1}{4} J_0(2 \theta_1),
\label{eq:W0-two modes}
\ee
while condition Eq.~\eqref{eq:h-cos2theta} reads
\be
h=J_0(2 \theta_1)
\label{eq:h-theta1-Bessel}
.\ee
Minimizing Eq.~\eqref{eq:W0-two modes} with respect to $\theta_1,$ we express $f$ through the optimal value of $\theta_1$:
\be
f=\frac{\kappa \theta_1- J_1(2\theta_1 ) }{2 J_1(\theta_1)}
\label{eq:f-theta1}.
\ee
Eqs.~\eqref{eq:h-theta1-Bessel} and \eqref{eq:f-theta1} define a parametric dependence of $f_{\rm c}$ on $h,$
which is shown in Fig.~\ref{Fig-Comparison} by the red dashed line. As seen, there is an excellent agreement (with a minor error  about $1\%$)  between the two-mode approximation and the exact solution.

\subsection{Correction to the  transition line } \label{sec:correction}
In this section, we find correction $\delta h$ to the transition line. Physically, this correction  arises   due to the excitation of modes which do not obey asymmetry condition  Eq.~\eqref{eq:assymetry-condition}. 
\subsubsection{Four-mode approximation}
Bearing in mind that the simplest solutions of this type satisfying the boundary conditions are the zeroth and second harmonics, we will seek a linear in $\phi_0$ correction to the  tw-mode solution in the form
$
\delta \theta(s)= \theta_0 + \theta_2 \cos(2 \pi s), 
$
 where 
 \be  \theta_0 \propto \phi_0,\quad \theta_2 \propto \phi_0.
 \label{eq:0-and- 2-propto-phi0}
 \ee  
 Thus, we now have four degrees of freedom, $\phi_0,~\theta_0,~\theta_1$ and $\theta_2,$ i.e. four-mode model.   
 For small $\phi_0$ both $\theta_0$ and $\theta_2$ are small and can be taken into account perturbatively. Substituting
 \be
 \theta(s) = \theta_0 + \theta_1 \cos( \pi s) + \theta_2 \cos( 2 \pi s)
 \label{eq:theta012}
 \ee  
 into constrain \eqref{eq:int-sin} and linearizing  it with respect to  $\theta_0$ and $\theta_2,$ we  obtain a condition relating  amplitudes of the zero- and  second-order modes within the linear approximation:
\begin{equation}
\theta_0 = \frac{J_2(\theta_1)}{J_0(\theta_1)} \theta_2.
\label{eq:theta0-theta2}
\end{equation}
Substituting now Eq.~\eqref{eq:theta012} into  Eq.~\eqref{eq:dim_F}, expanding the free energy up to the second order with respect to $\phi_0$   (having in mind Eq.~\eqref{eq:0-and- 2-propto-phi0}) and  expressing $\theta_0$ through $\theta_2$  with the use of Eq.~\eqref{eq:theta0-theta2}, we arrive at the following expression
\begin{equation}
\mathcal{W} = \mathcal{W}_0 +  \begin{pmatrix}   \phi_0, ~ \theta_2 \end{pmatrix} \hat A \begin{pmatrix} \phi_0 \\ \theta_2 \end{pmatrix},
\end{equation}
 where $\mathcal{W}_0$ is given by Eq.~\eqref{eq:W0-two modes},  and $\hat A$ is a $(2\times 2)$ matrix with the elements:

\aleq{
& a_{11} = \frac{1}{2} (h - J_0(2 \theta_1)),
\\
& a_{12} = a_{21} = \frac{1}{2 \theta_1} \left( \frac{2 J_0(2 \theta_1) J_1(\theta_1)}{J_0( \theta_1)} - J_1(2 \theta_1) \right),
\\
& a_{22} =\kappa + \frac{2 f J_1(\theta_1)^2}{\theta_1^2 J_0(\theta_1)} - \frac{2 J_0(2\theta_1) J_1(\theta_1)^2}{\theta_1^2 J_0(\theta_1)^2} + \frac{2 J_1(\theta_1) J_1(2\theta_1)}{\theta_1^2 J_0(\theta_1)} - \frac{6 f J_2(\theta_1)}{\theta_1^2} - \frac{3 J_2(2\theta_1)}{2\theta_1^2}
.
\label{eq:aij}
}
 The amplitude $\theta_1,$   on which the elements of the matrix $\hat A$ depend  is determined from the condition
$\partial \mathcal W_0/\partial \theta_1=0$ and therefore obey Eq.~\eqref{eq:f-theta1}.  Spontanous generation of both $\phi_0$ and $\theta_2$ occurs when one of the eigenvalues of $\hat A$ turns to zero, i.e. for $
\det \hat A=a_{11} a_{22} -a_{12}^2=0.$
From this equation we find that Eq.~\eqref{eq:h-theta1-Bessel} modifies:
\be
h=J_0(2 \theta_1) + \delta h
\label{eq:h-theta1-modified},
\ee
where correction  
\be
\delta h =  \frac {2 a_{12}^2 }{a_{22}}
\label{eq:dh}
\ee
arises  due to excitation of  the mode $\theta_2.$
Eqs.~\eqref{eq:f-theta1}, \eqref{eq:h-theta1-modified} and Eq.~\eqref{eq:dh} define parametrically the dependence of $f$ on $h$ 
(since $a_{22}$ depends on $f$ one has to substitute Eq.~\eqref{eq:f-theta1} into the r.h.s. of $a_{22}$ in Eq.~\eqref{eq:aij}). 

The presented derivation allows us to understand why the correction $\delta h $  is very small. The point is that, as is easy to see, the critical excitation force of the mode 
$\theta_2$ (for $\phi_0=0$) is sufficiently large: $f_{\rm b}^\prime= 4 \kappa -1. $
Accordingly, 
$f_{\rm b}^\prime - f_{\rm b} =3 \kappa \gg 1,$ 
 i.e. this mode is quite hard and is difficult to excite. As a consequence,
$a_{22} \propto \kappa \gg 1$  and $\delta h \propto 1/a_{22}$ is very small. Numerical estimates show that 
$\delta h \approx 10^{-3}$ for critical value of the bending rigidity, $\kappa=29,$ and decreases  with increasing $\kappa.$  

\subsubsection{Exact calculation of $\delta h$}    

Next, we perform exact calculation of $\delta h$ beyond four-mode approximation. To this end, we expand  over $\phi_0$  the correction  $\delta \theta$ to solution at zero $\phi_0$ 
\be
\delta \theta \approx \phi_0 \Theta_1 +  \phi_0^2 \Theta_2, 
\ee
substitute $\theta+ \delta \theta$ into Eq.~\eqref{eq:dim_F} and expand it over $\phi_0$ focusing on calculation  of squared-in-$\phi_0$ term
\be
\mathcal W_2
= \phi_0^2 
 \int_0^1  \left\{ \frac{\kappa}{2 \pi^2}  \left[ 2  \theta^\prime  \Theta_2^\prime +  \left( \Theta_1^\prime \right)^2  \right] - f \left( \Theta_2 \sin \theta + \frac{1}{2} \Theta_1^2  \cos \theta  \right) + \frac{h}{2} -  
 \frac{1}{2} \left[ (\Theta_1-1)^2 \cos (2 \theta) +  \Theta_2 \sin (2 \theta)  \right] 
\right\} ds.
\label{eq:W2}
\ee
Here, we took into account constrain $\int_0^1 ds \sin[\theta+ \delta \theta]=0, $  which yields Eq.~\eqref{eq:int-sin} and, 
\be
\int_0^1  \Theta_1 \cos\theta ~ds=0,
\label{eq:Theta1-cos}
\ee
in the  in the zero  and first order in $\phi_0$, respectively. Next, we integrate the first term  in Eq.~\eqref{eq:W2}
 by parts: $\int_0^1\theta^\prime \Theta_2^\prime  ds=-\int_0^1\theta^{\prime \prime} \Theta_2  ds $ and   substitute here $\theta^{\prime \prime}$ found from  Eq.~\eqref{eq:diff-theta}. As a result, $\Theta_2 $  drops out so that   $\mathcal W_2$ can be written in terms of $\theta$ and $\Theta_1$:
\be
\mathcal W_2= \frac{\phi_0^2}{2} [h- \langle \cos (2\theta) \rangle -\delta h],
\label{eq:W2-1}
\ee
 where
\be
\delta h = \left \langle f\Theta_1^2 \cos \theta + \Theta_1(\Theta_1-2)\cos(2 \theta) -\frac{\kappa (\Theta_1^\prime)^2}{\pi^2 }  \right\rangle.
\ee
Minimizing \eqref{eq:W0-dW} with respect to $\theta+ \delta \theta,$  and extracting linear in $\phi_0$ term we find Euler-Lagrange equation for $\Theta_1$:
\begin{equation}
\kappa  \Theta_1 '' + f \Theta_1 \cos \theta + (\Theta_1 - 1) \cos (2\theta) - \Lambda_1 \cos \theta = 0,
\label{eq:diff-theta1}
\end{equation}
 with the boundary conditions (BC) $\Theta_1^\prime(0)=\Theta_1^\prime(s)=0. \label{eq:theta1}$
Here $\Lambda_1$ is the first term in expansion of the Lagrange multiplier $\lambda$ over $\phi_0$:
 $\lambda \approx \phi_0 \Lambda_1 +\phi_0^2 \Lambda_2.$  One can search solution  of Eq.~\eqref{eq:diff-theta1} satisfying the BC in the form $\Theta_1= a + b \cos\theta,$ where $a$  and $b$ do not depend on $s.$ 
 Substituting this ansatz into  Eqs.~\eqref{eq:Theta1-cos}, \eqref{eq:diff-theta1},   using Eqs.~\eqref{eq:diff-theta} and equation
 $
 \kappa (\theta^\prime)^2/{\pi^2}=
 (f+\cos \theta)^2- (f+\cos \theta_0)^2
 $ (here $\theta_0$ is defined by Eqs.~\eqref{eq:s-theta} and  \eqref{eq:theta0-f}), we find
\be
\Theta_1=\frac{M_2- M_1\cos\theta}{f M_1+M_2},\qquad \Lambda_1=f- \frac{M_1(f+\cos \theta_0)^2}{f M_1+M_2},
\label{eq:theta1M}
\ee
 where 
 \be
 M_k=\langle(\cos\theta)^k \rangle.
 \ee
In order to calculate average in Eq.~\eqref{eq:W2-1}, we express $(\Theta_1^\prime)^2$ from  Eq.~\eqref{eq:diff-theta1} multiplied by $\Theta_1$ with the use of identity $\Theta_1 \Theta_1^{\prime \prime}= (\Theta_1 \Theta_1^\prime)^\prime - (\Theta_1^\prime)^2.$ Then, expression for $\delta h$ simplifies
\be
\delta h= -\langle \Theta_1 \cos(2 \theta)  \rangle .
\ee
Substituting in this equation $\Theta_1$ defined by   Eq.~\eqref{eq:theta1M}, we finally arrive at the following equation
\be
\delta h= \frac{-M_1^2 + M_2 - 2 M_2^2 + 2 M_1 M_3}{M_1 f+M_2  }.
\label{eq:deltah-M}
\ee
For small bending angles, $ |\theta|<\theta_0 \ll 1,$ Eq.~\eqref{eq:deltah-M} yields
\be
\delta h \approx \frac{5}{4} ~\frac{\langle \theta^4\rangle -\langle \theta^2\rangle^2}{1+f} \approx \frac{5}{32} \frac{\theta_0^4}{f}
\ee
for $f \gg 1.$

The correction $\delta f_{\mathrm{c}}$ to $f_{\mathrm{c}}$ due to presence  of $\delta h$ decreases with increasing $\kappa$ and with increasing $h.$ This  correction  reaches  maximal value, $\delta f_{\mathrm{c}}^{\rm max},$  for $h=0$ and for critical value of the bending rigidity, $\kappa=29.$ Numerical estimates show  that $ \delta f_{\rm c}^{\rm max} /(\kappa -1)  \lesssim 10^{-3}, $ so that this correction is practically  invisible being plotted in Fig.~ \ref{Fig-Comparison}. 

\clearpage 

\section{First order transition: Details of calculation}

Let us fix $\kappa$ and consider some value of the magnetic field slightly less than $h_{\mathrm{tc}}(\kappa)$: $h \lesssim h_{\mathrm{tc}}(\kappa)$. Since $h_{\mathrm{tc}}$ decreases with $\kappa$, in this case $\kappa<\kappa_{\mathrm{tc}}(\theta_{\mathrm{c}})$, where $\theta_{\mathrm{c}}$ obeys $h=J_0(2 \theta_{\mathrm{c}})$.
Expanding the energies $W_1(\theta_1^<)$ and $W_0(\theta_1^>)$ in a series near the point $\theta_{\mathrm{c}}$, we obtain:
\be
\begin{aligned}
\delta W_1 &= -\delta t \, \delta f \, J_1(\theta_c) - \frac{\delta t^2}{2}\,\varepsilon - \frac{\delta t^3 \, G_c(\theta_c)}{6}, \\
\delta W_0 &= \frac{B\,\delta p^2}{2} - \delta p \, \delta f \, J_1(\theta_c),
\end{aligned}
\label{eq:W0-W1-expansion}
\ee
where
\be
\delta f = f - f_0(\theta_c, \kappa),~
\delta t = 
\theta_1^<- \theta_{\mathrm{c}},~
\delta p = \theta_1^> - \theta_{\mathrm{c}},
\ee
\be
\varepsilon = \frac{\theta_{\mathrm{c}} \, J_2(\theta_{\mathrm{c}})\,\bigl[\kappa_{\mathrm{tc}}(\theta_c) - \kappa\bigr]}{2\,J_1(\theta_{\mathrm{c}})},
\quad
B(\theta_{\mathrm{c}}) = \frac{4\,J_1^2(2\theta_{\mathrm{c}})}{J_0(2\theta_{\mathrm{c}})}.\ee
The function $G_{\rm c},$ which  is the third  derivation of the energy, $G_{\rm} (\theta_{\rm c})=W_1^{'''}(\theta_{\rm c}), $ is given by 
 \be
  \begin{aligned}
    G_{\rm c}(\theta_c) &= \frac{24\,J_1^3(2\theta_c)}{J_0^2(2\theta_c)}
- \frac{J_0(2\theta_c)\,J_1(\theta_c)}{J_2(\theta_c)}
- \frac{\bigl[22\,\theta_c\,J_0(\theta_c) - 45\,J_1(\theta_c)\bigr]J_1(2\theta_c)}{\theta_c\,J_2(\theta_c)}\\
& - \frac{4\bigl[-2\theta_c\,J_0(\theta_c) + (4+\theta_c^2)\,J_1(\theta_c)\bigr]J_1^2(2\theta_c)}{\theta_c^2\,J_0(2\theta_c)\,J_2(\theta_c)}.
\end{aligned}
\label{eq-Gc}
\ee
Several comments should be made regarding the expansions in Eq.~\eqref{eq:W0-W1-expansion}. First, we have omitted the term corresponding to $\delta t=\delta p=0$, since $W_1(\theta_1^<=0)=W_0(\theta_1^>=0)$ (hence, we replaced $W_{1,0} \to \delta W_{1,0}$). Second, since $\kappa<\kappa_{\rm tc}(\theta_{\rm c})$, the parameter $\varepsilon>0$ and, as a consequence, to find the minimum with respect to $\delta t$ it is necessary to take into account the cubic term, $\propto \delta t^3$, in the expansion of $\delta W_1$, whereas in the expansion of $\delta W_0$ it is sufficient to restrict oneself to the second-order term (since $B >0$). Note also that in all terms of the expansion in $\delta t$ and $\delta p$ we have retained only the leading terms, discarding terms such as $\delta t^2 \delta f$ and the like.

Next, in accordance with Eq.~\eqref{eq:1-type-conditions}, we minimize $\delta W_1$ and $\delta W_0$ with respect to $\delta t$ and $\delta p$, respectively.
The minima are reached at the points
\be \delta t^{\min} = -\frac{\epsilon + \sqrt{-2\,G_c[\theta_c]\,J_1(\theta_c)\,\delta f + \epsilon^2}}{G_c[\theta_c]},
\qquad
\delta p^{\min} = \frac{J_1(\theta_c)\,\delta f}{B[\theta_c]},
\ee
The corresponding energies are equal to
\begin{align}
W_{1}^{\min}(\delta f) &= -\frac{\left(\epsilon + \sqrt{-2\,G_c[\theta_c]\,J_1(\theta_c)\,\delta f + \epsilon^2}\right)\left(-4\,G_c[\theta_c]\,J_1(\theta_c)\,\delta f + \epsilon\left(\epsilon + \sqrt{-2\,G_c[\theta_c]\,J_1(\theta_c)\,\delta f + \epsilon^2}\right)\right)}{6\,G_c[\theta_c]^2},
\\
W_{0}^{\min}(\delta f) & = -\frac{J_1(\theta_c)^2\,\delta f^2}{2\,B[\theta_c]}.
\end{align}
In accordance with Eq.~\eqref{eq:1-type-conditions}, it remains to equate $W_{1}^{\min}(\delta f)$ and $W_{0}^{\min}(\delta f)$ and find the value $\delta f_1$ corresponding to the first-order transition.

Let us study the behavior of $W_{1,0}^{\min}(\delta f)$ with $\delta f$. For zero shift, $\delta f=0$, we have
$$ W_{1}^{\min}[0] = -\frac{2\,\epsilon^3}{3\,G_c[\theta_c]^2},  \quad W_{0}^{\min}[0] = 0 .$$
As $\delta f$ increases, the minimum energy $W_{1}^{\min}[\delta f]$ decreases rapidly and at
\be
\delta f_1 = \frac{3}{4}\cdot\frac{\epsilon^2}{2\,G_c[\theta_c]\,J_1(\theta_c)},
\label{eq:df}
\ee
vanishes.
At the same time, the minimum energy $W_{0}^{\min}[\delta f] \propto \varepsilon^4$ and can be neglected. From formula Eq.~\eqref{eq:df} we easily obtain expression
\be
  Q_{\mathrm{tc}}(\theta_{\rm c})=\frac{3\, \theta_{\rm c}^2 \, J_2^2(\theta_{\rm c})}{32 \, J_1^3(\theta_{\rm c}) \, G_{\rm c}(\theta_{\rm c})} \left( \frac{\kappa_{\rm c}'(\theta_{\rm c})}{h'(\theta_{\rm c})} \right)^2.
  \ee
Here, $\kappa_{\rm c} (\theta_{\rm c})$  and   $h (\theta_{\rm c})$ are given by Eq.~\eqref{eq:h1-kappa-c} of the main text,  while $G_{\rm} (\theta_{\rm c}) $  is given by Eq.~\eqref{eq-Gc}.

\clearpage 
\section{Energy landscapes corresponding to different hysteresis patterns }
In this section we present landscapes of the energy \eqref{eq:W} for four values of force, $f=56.5$, $59.0$, $59.8$, and $60.1,$ corresponding to different panels of Fig.~\ref{Fig-hyster}

\begin{figure*}[h!]
\centerline{\includegraphics[width=0.8\textwidth]{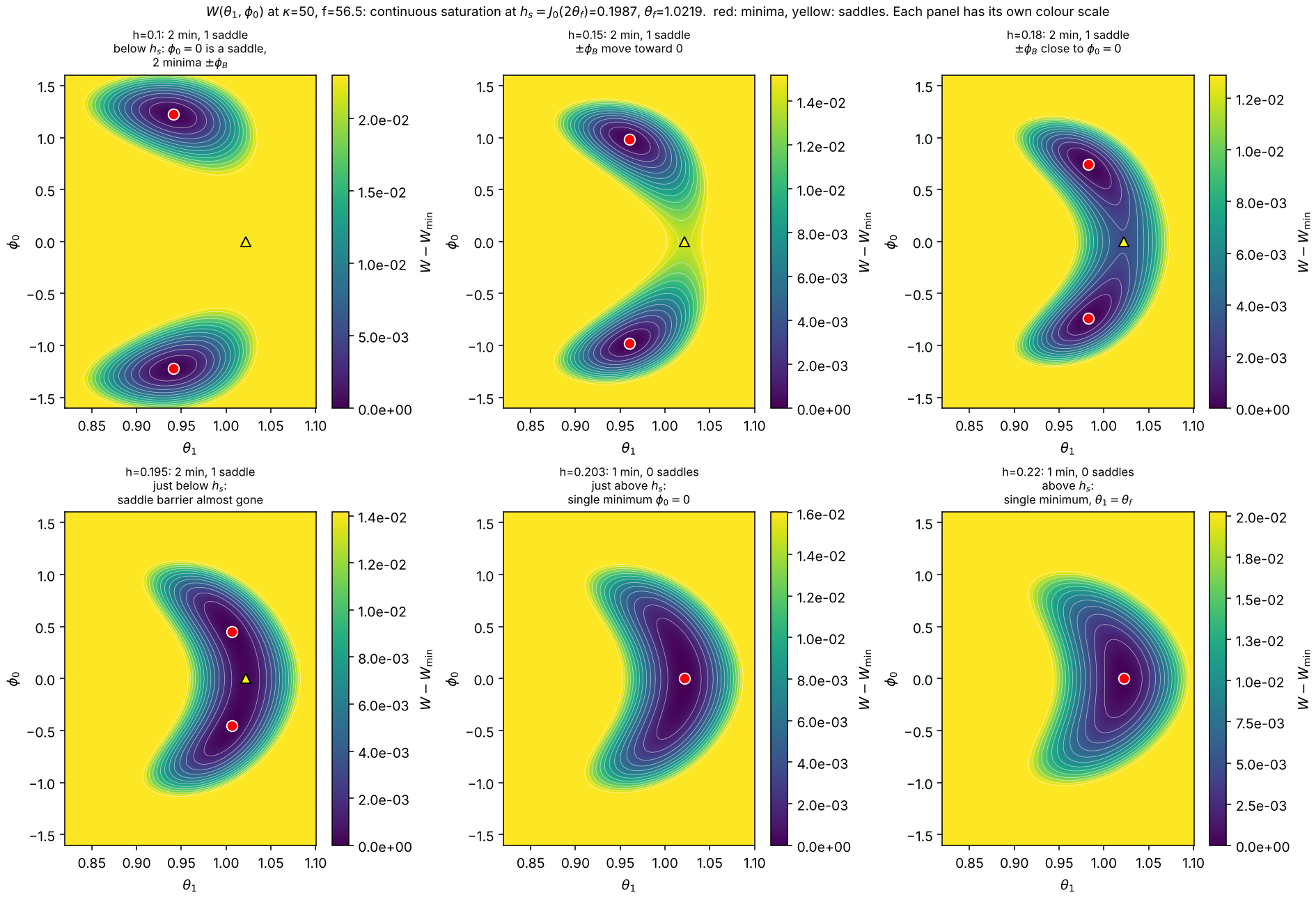}}
\caption{\label{Fig-hys:55} Density plots of the free energy $\mathcal{W}$, see Eq. \eqref{eq:W}, for $\kappa=50$ and $f=56.5$, at six increasing values of the field $h$ ($0.1$, $0.15$, $0.18$, $0.195$, $0.203$, $0.22$). The colour shows $\mathcal{W}-\mathcal{W}_{\min}$, where $\mathcal{W}_{\min}$ is the lowest value in the plotted window of each panel. 
White lines marks levels of equal $\mathcal{W}$. Red circles mark minima and yellow triangles mark saddle points, which were found by solving $\partial_{\theta_1}\mathcal{W}=\partial_{\phi_0}\mathcal{W}=0$ numerically and classified by the eigenvalues of the Hessian. The panel titles give the number of minima and saddles inside the window shown. The window covers $0.8<\theta_1<1.1$ and $|\phi_0|<1.6$, so the states at $\phi_0=\pi$ are outside it. Below $h=h_c=0.2$ (the top row and left panel in the bottom row) the point with $\phi_0=0$ is a saddle between two minima at $\phi_0=\pm\phi_B$. Above $h>h_c$ (middle and right panels in the bottom row) the state $\phi_0=0$ is the only minimum.}
\end{figure*}

\begin{figure*}[t]
\centerline{\includegraphics[width=0.8\textwidth]{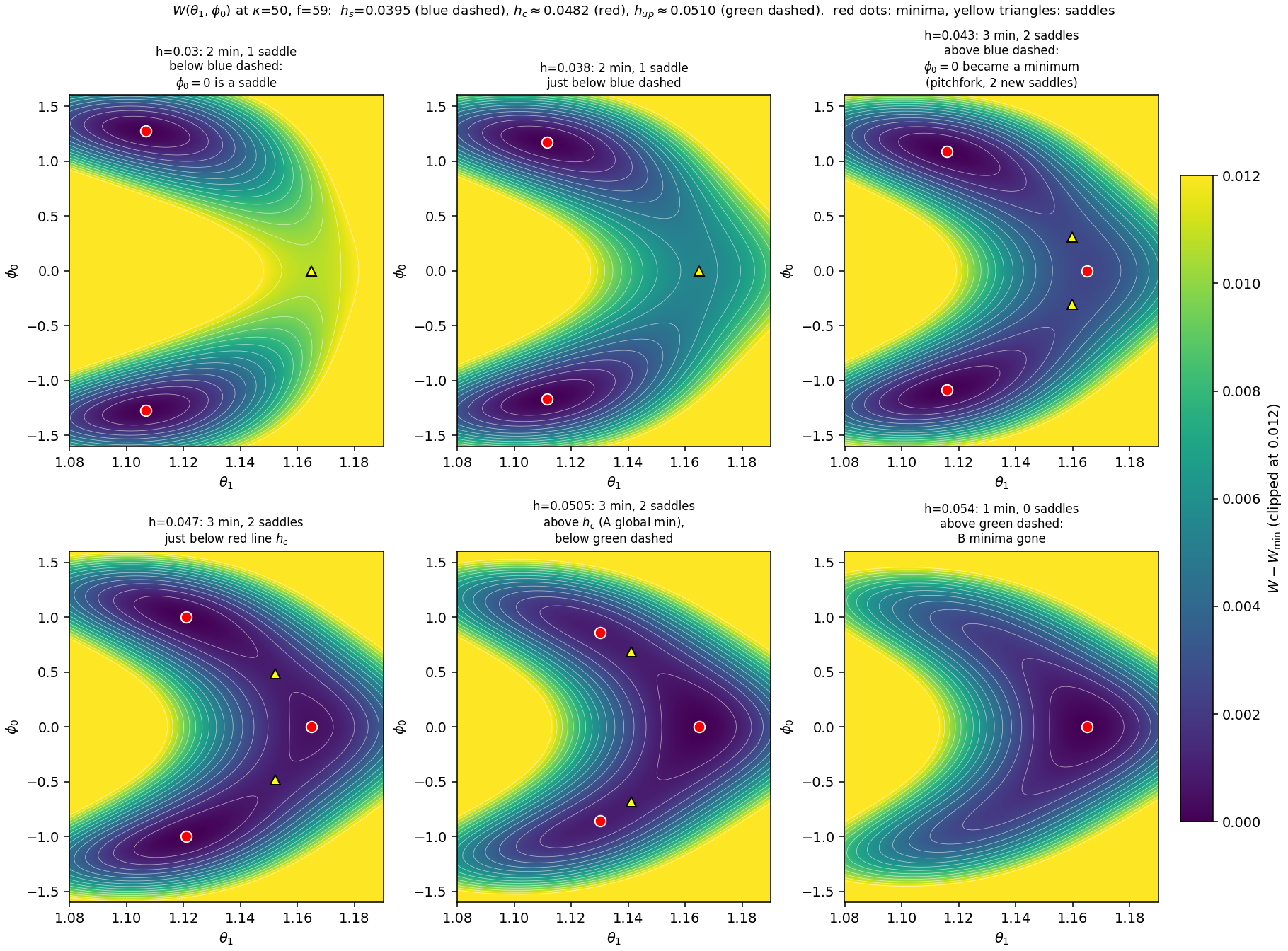}}
\label{Fig-hys:59} 
\caption{Density plots of the free energy $\mathcal{W}$, see Eq. \eqref{eq:W}, for $\kappa=50$ and $f=59$, at six increasing values of the field $h$ ($0.030$, $0.038$, $0.043$, $0.047$, $0.0505$, $0.054$). The colour shows $\mathcal{W}-\mathcal{W}_{\min}$, where $\mathcal{W}_{\min}$ is the lowest value in the plotted window of each panel. 
White lines marks levels of equal $\mathcal{W}$. Red circles mark minima and yellow triangles mark saddle points, which were found by solving $\partial_{\theta_1}\mathcal{W}=\partial_{\phi_0}\mathcal{W}=0$ numerically and classified by the eigenvalues of the Hessian. The panel titles give the number of minima and saddles inside the window shown. The window covers $1.08<\theta_1<1.19$ and $|\phi_0|<1.6$, so the states at $\phi_0=\pi$ are outside it. Below $h=h_c=0.0395$ (right and middle panels in the top row) the point with $\phi_0=0$ is a saddle between two minima at $\phi_0=\pm\phi_B$. Just above this magnetic field (right panel in the top row) it becomes a minimum, and two new saddles appear next to it, so three minima coexist. At $h_1\simeq0.0482$ the energies of the states with $\phi_0=0$ and $\phi_0 \pm\phi_B$ are equal (first-order transition). For $h_1<h<h_{\mathrm{i}}\simeq0.0510$ (middle panel in the bottom row) the state $\phi_0=0$ is the global minimum, and the $\phi_0=\pm\phi_B$ minima are metastable. At $h_{\mathrm{i}}$ they merge with their saddles and disappear, and for $h>h_{\mathrm{i}}$ (right panel in the bottom row) only $\phi_0=0$ remains.}
\end{figure*}

\begin{figure*}[t]
\centerline{\includegraphics[width=0.8\textwidth]{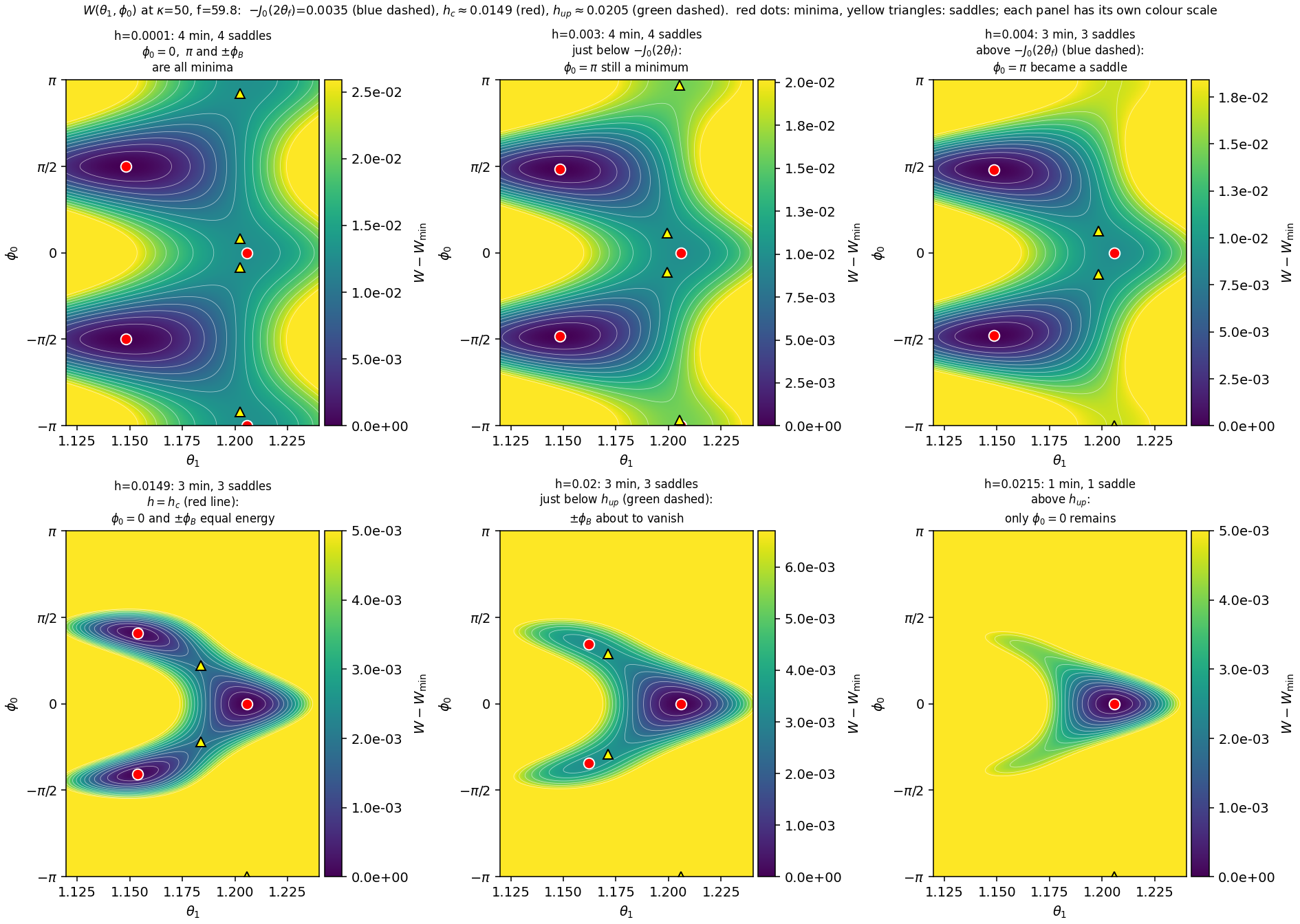}}
\caption{\label{Fig-hys:59p8} Density plots of the free energy $\mathcal{W}$, see Eq. \eqref{eq:W}, for $\kappa=50$ and $f=59.8$, at six increasing values of the field $h$ ($0.0001$, $0.003$, $0.004$, $0.0149$, $0.02$, $0.0215$). The colour shows $\mathcal{W}-\mathcal{W}_{\min}$, where $\mathcal{W}_{\min}$ is the lowest value in the plotted window of each panel. 
White lines marks levels of equal $\mathcal{W}$. Red circles mark minima and yellow triangles mark saddle points, which were found by solving $\partial_{\theta_1}\mathcal{W}=\partial_{\phi_0}\mathcal{W}=0$ numerically and classified by the eigenvalues of the Hessian. The panel titles give the number of minima and saddles inside the window shown. The window covers $1.12<\theta_1<1.3$ and $|\phi_0|\leqslant \pi$. For $h<h_c=0.0035$ (left and middle panels in the top row) the points with $\phi_0=0,\pi$ are local minima and $\phi_0=\pm\phi_B$ ($\phi_B\simeq\pi/2$) are the global minima. For $h_c<h\leqslant h_1=0.0149$ (right panel in the top row) the minimum at $\phi_0=\pi$ becomes a saddle while the other minima remains and compete.  
For $h_1<h<h_i$ (middle panel in the bottom row) there are three minima with the global one at $\phi_0$. For $h_i<h$ (right panel in the bottom row) the only minimum is at $\phi_0=0$. 
}
\end{figure*}

\begin{figure*}[h!]
\centerline{\includegraphics[width=0.8\textwidth]{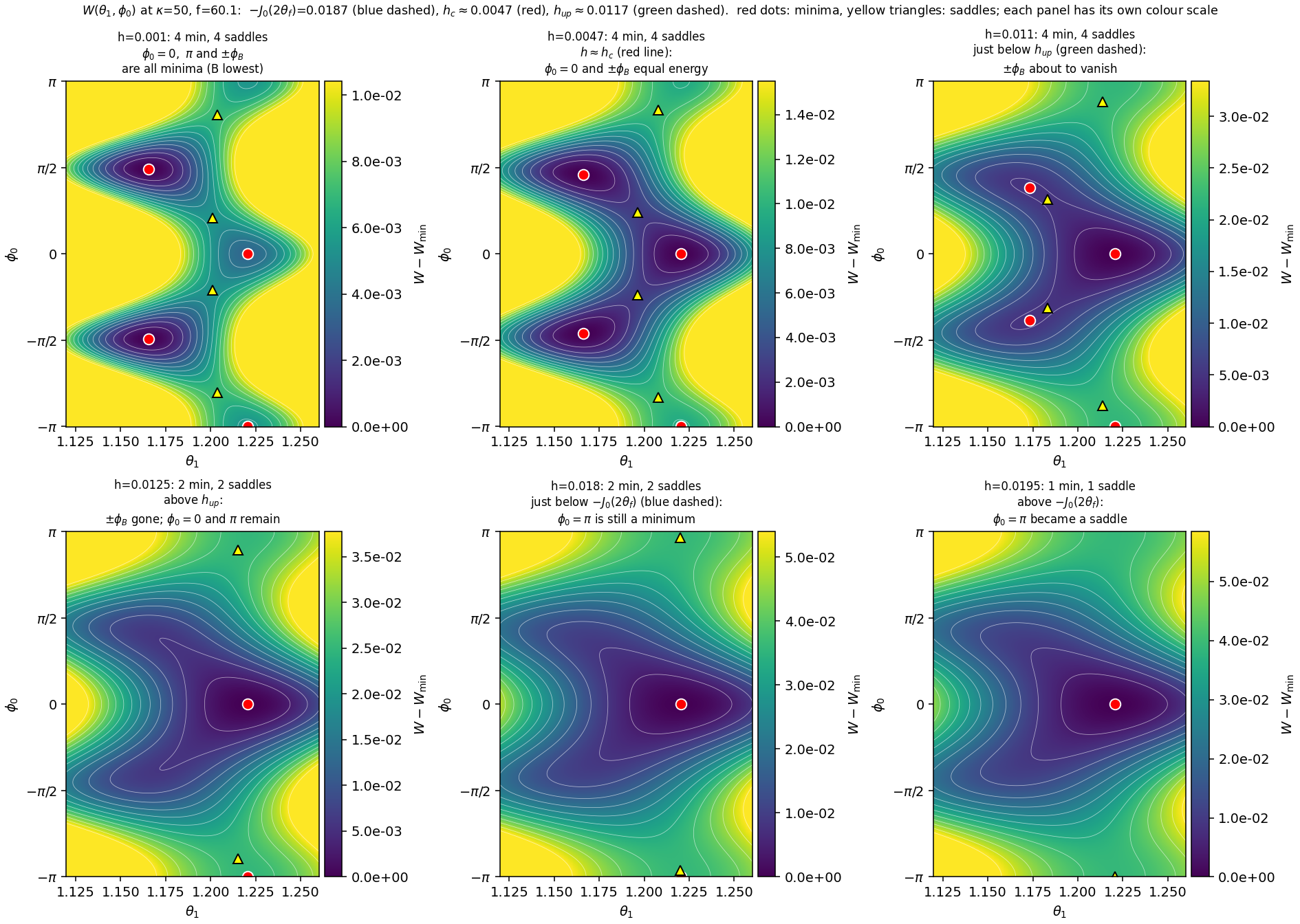}}
\caption{\label{Fig-hys:60p1} Density plots of the free energy $\mathcal{W}$, see Eq. \eqref{eq:W}, for $\kappa=50$ and $f=60.1$, at six increasing values of the field $h$ ($0.001$, $0.0047$, $0.011$, $0.0125$, $0.018$, $0.0195$). The colour shows $\mathcal{W}-\mathcal{W}_{\min}$, where $\mathcal{W}_{\min}$ is the lowest value in the plotted window of each panel. 
White lines marks levels of equal $\mathcal{W}$. Red circles mark minima and yellow triangles mark saddle points, which were found by solving $\partial_{\theta_1}\mathcal{W}=\partial_{\phi_0}\mathcal{W}=0$ numerically and classified by the eigenvalues of the Hessian. The panel titles give the number of minima and saddles inside the window shown. The window covers $1.12<\theta_1<1.3$ and $|\phi_0|\leqslant \pi$. For $h<h_1=0.0047$ (left panel in the top row) the points with $\phi_0=0,\pi$ are local minima and $\phi_0=\pm\phi_B$ ($\phi_B\simeq\pi/2$) are the global minima. Also there are  four saddles between them. At $h=h_1=0.0047$ (middle panel in the top row)  
the four minima becomes of the equal depth. For $h_1<h<h_i$ (right panel in the top row) the four minima remains but the global one is at $\phi_0=0$. For $h_i<h<h_c$ (left and middle panels in the bottom row) there are four two minima at $\phi_0=0$ (global) and $\phi_0=\pi$. At $h<h_c$ (right panel in the bottom row) the only minima at $\phi_0=0$ survives. 
}
\end{figure*}

\clearpage
\section{Fourth-order expansion of dimensionless free energy}
\begin{figure}[h!]
\centerline{\includegraphics[width=0.5\textwidth]{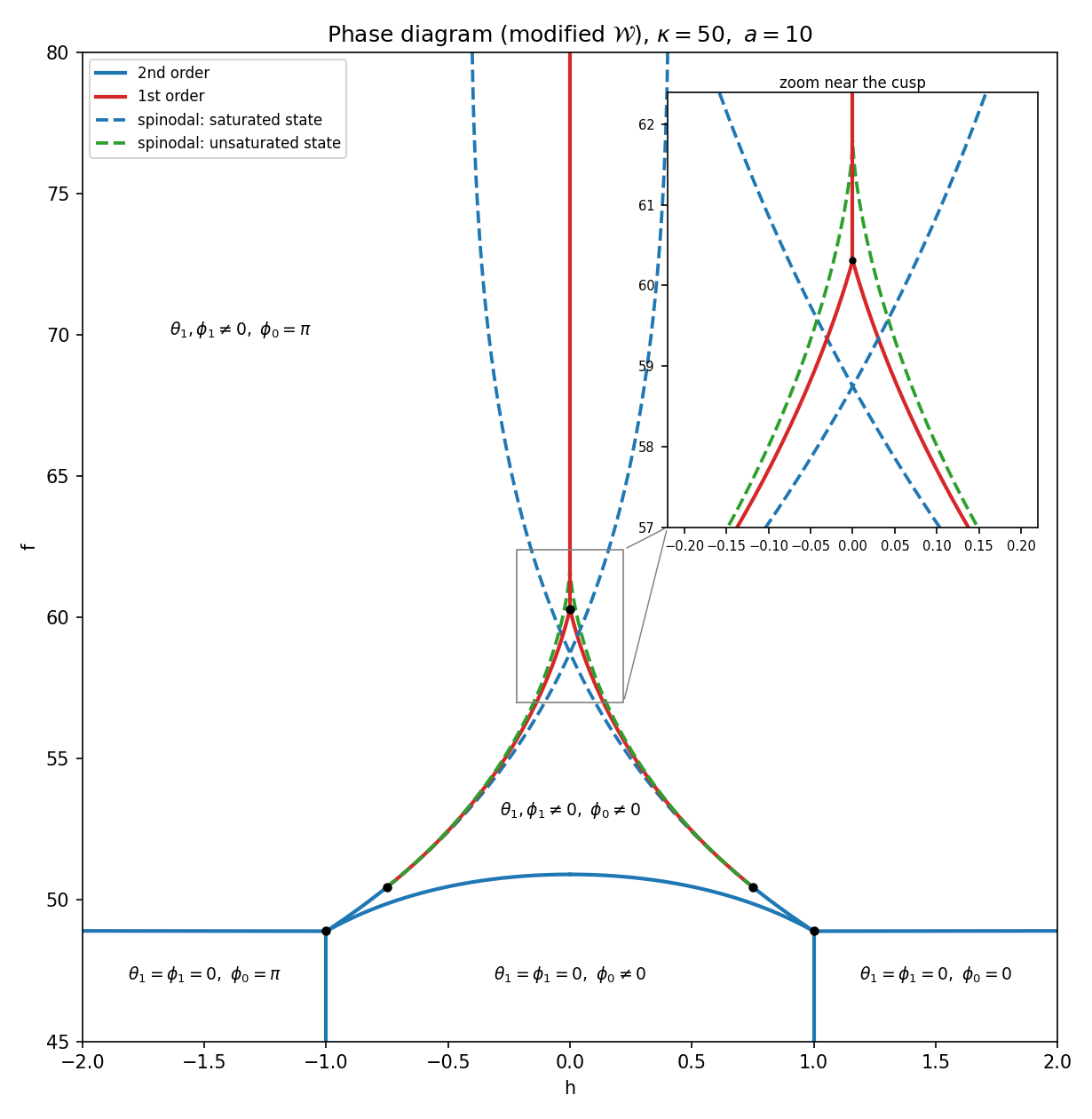}}
\caption{Phase diagram for $\kappa=50$ and $a=10$. The tricritical points are at $h_{\mathrm{tc}}\simeq\pm 0.75$ and $f_{\mathrm{tc}}\simeq50.46$. The spinodal cross $h=0$ at $f=58.75$ while the 1st order line finished at $h=0$ at $f_2=60.31$ and a unstable green dashed line at $f_{\mathrm{i}}\simeq 61.80$.
}
\label{fig:phase-diag:3modes}
\end{figure}

Expanding  Eq.~\eqref{eq:F:lambda:s}  of the main text up to fourth order with respect to  $\phi_0,\phi_1$ and $\theta_1$ yields  
\begin{gather}
\mathcal{W} \simeq \left (\frac{1}{4} - h+f\right ) 
+\frac{h-1}{2} \phi_0^2 
+\frac{1}{4} \begin{pmatrix}
\phi_1 & \theta_1 
\end{pmatrix}
\begin{pmatrix}
h-1 +  a & 1 \\ 
 1 &   \kappa-1-f 
 \end{pmatrix}
 \begin{pmatrix}
  \phi_1\\
 \theta_1 
 \end{pmatrix}
 +\frac{4-h}{24} \phi_0^4 +\frac{4-h}{8} \phi_0^2\phi_1^2 + \frac{4-h}{64} \phi_1^4
\notag \\
-\phi_0^2 \phi_1 \theta_1 - \frac{\phi_1^3\theta_1}{4}+\frac{\phi_0^2\theta_1^2}{2}
+\frac{3\phi_1^2\theta_1^2}{8} - \frac{\phi_1\theta_1^3}{4}
   + \frac{4+f}{64}\theta_1^4 
   \label{eq:pert:full:111}
 \end{gather} 
 The phase disgram  found from this energy for $a=10$ and  $\kappa=50$ is shown in  Fig. \ref{fig:phase-diag:3modes}.

\end{document}